# Atomic structures from composition and collision area

Yaochen Han[1], Jinming Mu[2], Jiehao Kou[1], Yuxiang Yin[1], Tianxiang Sun[1], Lixin He[2,3]*, Qiuying Du[4]* & Jicheng Feng[1]*

*[1]State Key Laboratory of Quantum Functional Materials, School of Physical Science and Technology, ShanghaiTech University, Shanghai 201210, China.*

*[2]Anhui Province Key Laboratory of Quantum Network, University of Science and Technology of China, Hefei 230026, China.*

*[3]Institute of Artificial Intelligence, Hefei Comprehensive National Science Center, Hefei 230088, China.*

*[4]College of Physics and Electronic Information, Inner Mongolia Key Laboratory of Applied Condensed Matter Physics, Inner Mongolia Normal University, Hohhot 010022, China.*

**Correspondence to Jicheng Feng (fengjch@shanghaitech.edu.cn), Qiuying Du (20220010@imnu.edu.cn) and Lixin He (helx@ustc.edu.cn).*

Knowing the three-dimensional atomic structures of molecules and clusters is fundamental to understanding their reactivity and assembly. A ring of carbon atoms and a hollow cage can share a chemical formula. How the atoms are arranged determines which sites a reactant can reach. Yet binding to another species or landing on a surface can rearrange those very sites that govern chemistry. To gain this structural information still remains a central challenge. Here we show that a chemical formula and a single collision area directly guide the three-dimensional placement of atoms without a predefined bond map. Our equivariant generative model, Area2Atom, recovers structures within 1 Å for over 90% of unseen clusters and molecules, boosts exact molecular bonding recovery 2.6-fold over composition alone and compresses quantum-chemical cluster searches by an order of magnitude. For measured areas across unseen clusters, Area2Atom proposes their atomic structures with collision areas matching those of measurements to ~1 $Å^2$, while sweeping the prescribed area reveals how chemical bonding governs three-dimensional shape across 50 elements. Converting a single global observable into atomic coordinates establishes a direct bridge from measurements to atomic structure, reactivity and atomic assembly.

# Main text

How atoms are arranged in space dictates the electronic structure, chemical reactivity and assembly behaviour of matter at atomic scale. Does a cluster bring a catalytic site to a surface, or does the site form when the cluster lands? Answering this question requires knowing the atomic arrangement before contact (*1*). Whereas microscopy resolves large biological assemblies (*2*) and machine-learning models predict the structures of proteins (*3–5*) and periodic crystals (*6*, *7*), determining the structures of free clusters and small molecules still relies on inferring atomic positions from global measurements made on the intact particle. In ion mobility–mass spectrometry, the drift of an ion through a buffer gas yields an effective collision cross-section (*8*, *9*)—hereafter called the collision area—alongside its chemical composition. At a fixed composition, this single geometric quantity distinguishes carbon rings from hollow cages (*10*), compact silicon clusters from elongated ones (*11*), and planar gold clusters from three-dimensional (3D) structures (*12–15*).

Given a 3D structure, ion–gas collision simulations (*16–18*) or machine-learning predictors (*19*, *20*) can accurately estimate its collision area. The inverse problem is fundamentally ill-posed because distinct isomers of the same formula can share nearly identical areas. In practice, researchers typically search for low-energy isomers, refine them with density functional theory (DFT) and only then compare calculated areas with experiment (*11*)—a post-hoc step that cannot recover structures missed during the initial search. Complementary machine-learning approaches map mass and collision area to one-dimensional molecular strings (*21*), infer connectivity from fragmentation spectra (*22–24*), generate 3D coordinates without experimental geometric constraints (*25–36*) or accelerate energy-based cluster searches (*37–39*) (Table S1). The open question is whether a single global collision area can guide the placement of individual atoms in 3D space from the outset, even when chemical bonds are unknown.

Here we introduce Area2Atom, an equivariant generative model that builds 3D atomic structures of clusters and small molecules directly from a chemical formula and a collision area. Starting from random atomic positions, the model uses the target area at every step to guide atom placement without predefined bonds, generating an ensemble of candidate isomers in about 1 s. Across unseen formulas spanning 50 elements, Area2Atom recovers structures within 1 Å of the reference for 92.0% of clusters (median error, 0.28 Å) and 90.6% of small molecules, increases exact molecular bonding recovery 2.6-fold over composition alone, and compresses downstream DFT searches by an order of magnitude while matching or improving on reference energies for 23 of 30 evaluated clusters. When applied to experimental measurements—including multi-peak populations and chemical families absent from training—Area2Atom proposes structural candidates for free clusters with ~1 $Å^2$ area agreement (0.84 $Å^2$ median error on our measurements and 1.31 $Å^2$ mean error on unseen clusters). Sweeping the prescribed area at fixed composition further reveals how chemical bonding restricts the geometric pathways available to different elements, providing a physical basis for linking global observables to atomic structure and reactivity.

# Results

## Placing atoms without specifying bonds

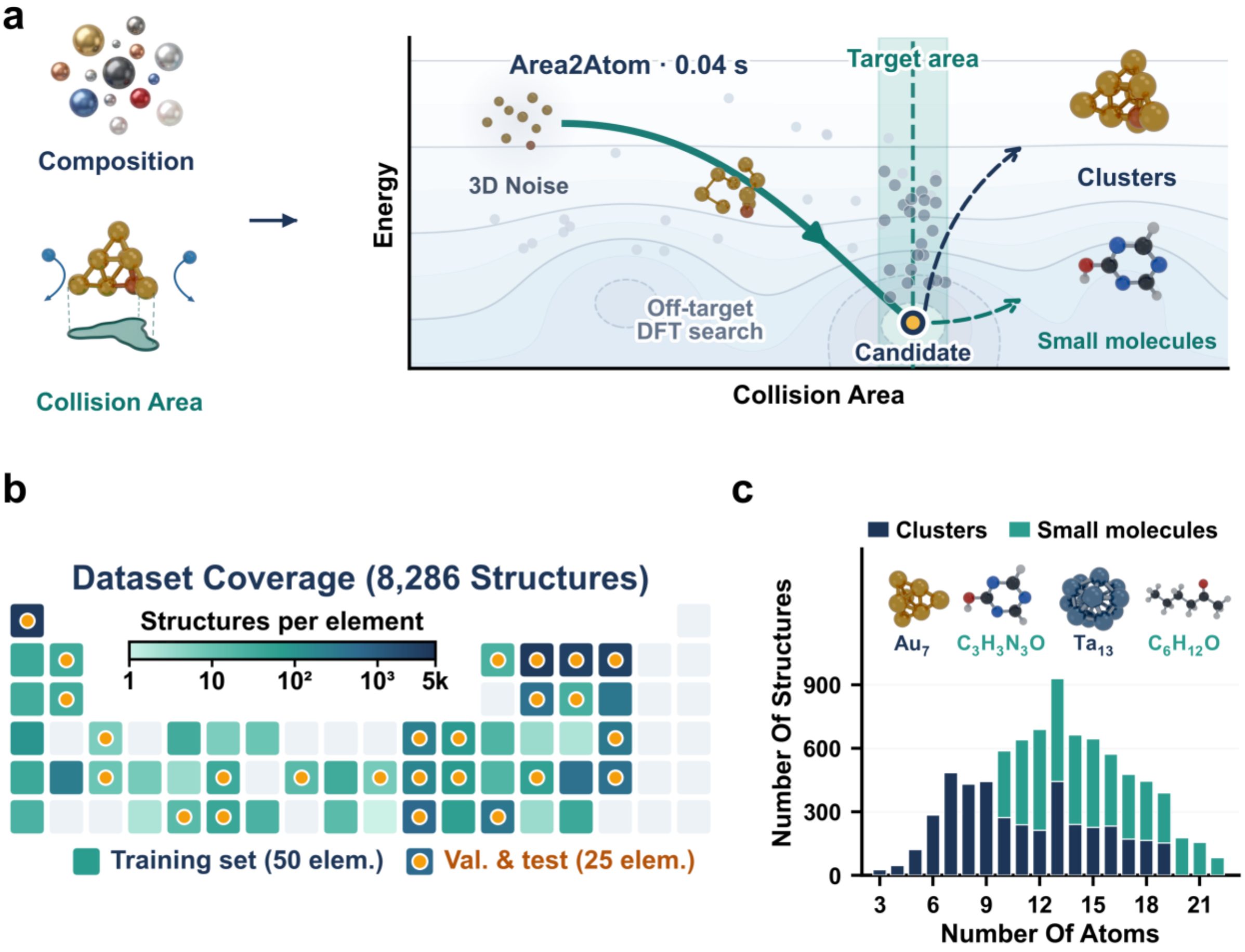

**Fig. 1 | The formula specifies the atoms and the collision area guides their placement.** **a,** Area2Atom starts with randomly placed atoms and uses the target area to guide their rearrangement. The energy landscape is schematic. The time shown is for generating one candidate. **b,** Elements in the initial collection of 8,286 structures. Shading indicates the number of structures containing each element. Orange dots mark the 25 elements in the combined validation and test sets. **c,** Size distributions of 4,191 clusters and 4,095 small molecules before exclusion of one cluster from training (Methods).

Area2Atom learns to move atoms from random positions towards plausible structures using a procedure called flow matching (*28*, *30*) (Fig. 1a and Fig. S1). At each of 40 steps, the model predicts how far and in which direction to move each atom. These steps have no physical timescale. Rotating or reflecting the starting arrangement transforms the predicted movements in the same way, a property known as equivariance (*32–34*, *40*). To help distinguish size from shape, we supply the area at each step both directly and scaled by the number of atoms. Generating one candidate takes about 0.04 s on a single graphics processing unit (GPU). We evaluate energies and collision areas separately.

We paired 8,285 DFT-optimized structures with collision areas calculated in nitrogen (*17*, *18*) (Fig. 1b,c). The collection spans 50 elements and comprises 4,190 clusters of 3–19 atoms and 4,095 small molecules of 10–22 atoms drawn from carbon, hydrogen, nitrogen and oxygen (*41*). We kept all structures with the same formula together when dividing the data into training, validation and test sets (Fig. S2 and Table S2). Each test formula was therefore new to the model.

### Accounting for symmetry improves atomic positions

Physical structures are invariant under rigid rotations and the exchange of identical atoms, yet raw Cartesian coordinates are not. Without accounting for both symmetries, a generative model penalizes physically identical predictions during training. Aligning each reference to the initial atomic cloud by rotation and same-element atom matching (*29*, *42*, *43*) cut the training error across 32 clusters from 2.13 without alignment to 0.91 with rotation alone and 0.13 with both operations (Fig. S3a), while reducing coordinate reconstruction errors from 0.98 to 0.27 and 0.13 Å (Fig. S3b).

Even with symmetry alignment, deterministic trajectories occasionally collapsed identical atoms onto one another: of 74 atomic overlaps (interatomic distance below 0.5 Å, shorter than any chemical bond) across 3,060 unperturbed validation candidates from six checkpoints, 70 involved atoms of the same element (Fig. S3c and Fig. S4a). Introducing small stochastic perturbations early in sampling (*35*) ($\eta = 0.35$) breaks this symmetry-induced collapse, eliminating all six overlaps across 510 validation candidates from the final model while minimizing the median closest-candidate error at 0.79 Å (Fig. S3c and Fig. S4b). For example, in $Sn_{13}$, two tin atoms starting 0.73 Å apart collapsed to 0.16 Å without perturbations but separated to 3.02 Å with them (Fig. S3d).

### How much does the area narrow the search?

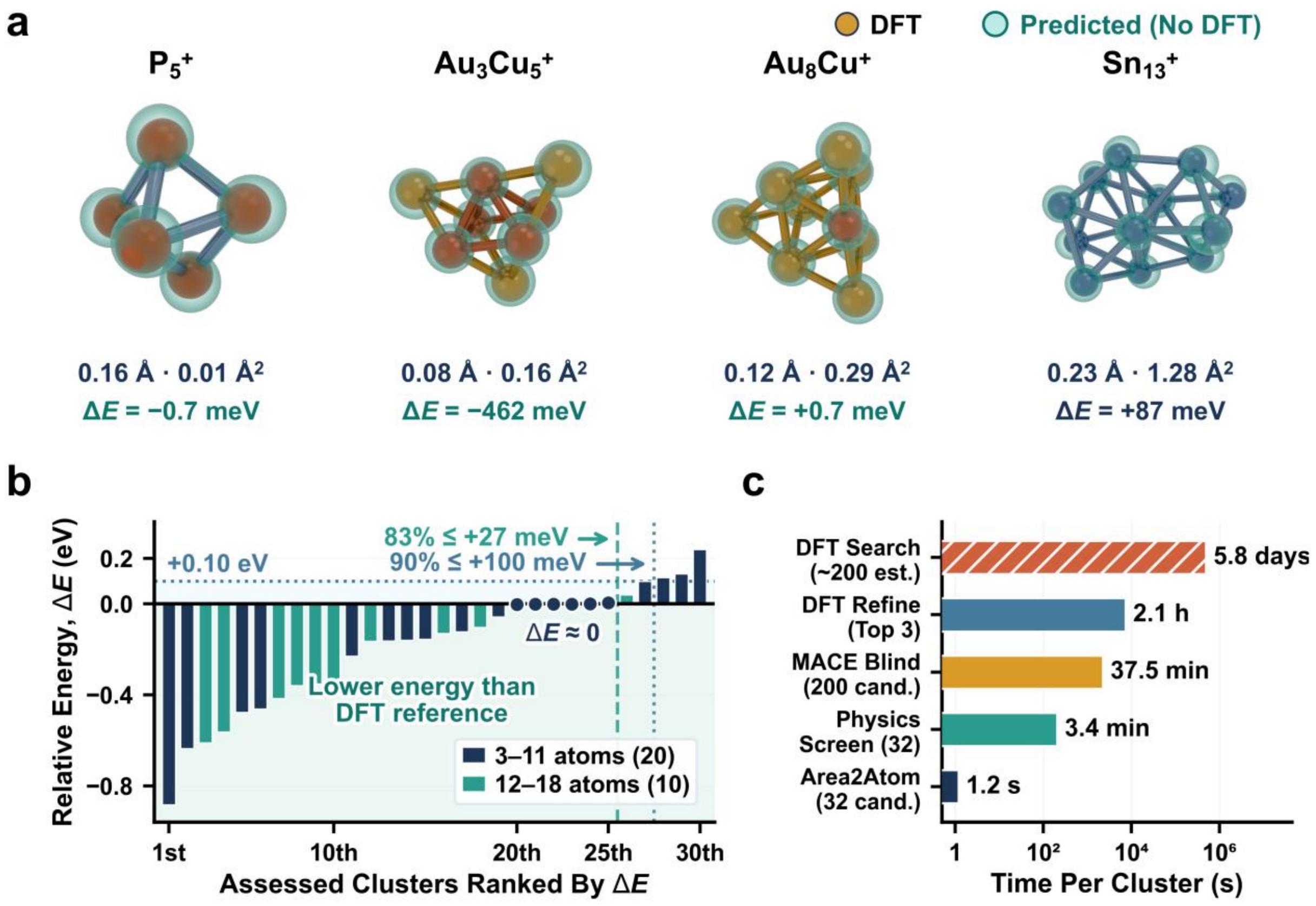

**Fig. 2 | For 23 of 30 clusters, a candidate matches or falls below the reference energy.** **a,** Top-ranked structures before (teal) and after (solid) DFT optimization. Labels give atomic displacement, absolute difference in collision area and energy relative to the reference (Table S5). **b,** Lowest DFT energy among the top three candidates relative to the reference ($\Delta E$) for 22 validation and 8 test clusters. Colours distinguish clusters of 3–11 and 12–18 atoms. **c,** Times per cluster for generation, screening, random search and DFT refinement. The hatched bar extrapolates the DFT time for three candidates to 200 structures.

We first asked how often 32 candidates generated with a simulated area included a close match to a known structure. For each of 113 test clusters spanning 17 formulas, we aligned each candidate with the reference and calculated the root-mean-square deviation (RMSD) of the atomic positions. For 104 clusters (92.0%), at least one candidate lay within 1 Å (0.1 nm) of the reference. The median RMSD of the closest candidate was 0.28 Å. We also inferred bonds from interatomic distances. The closest candidate and the reference shared a median of 98% of the bonds present in either structure (Table S3a).

Could we select a close match without knowing the reference structure? We ranked candidates by their energy after minimization and by agreement with the target area. Of the 104 sets containing a match, 61 retained one among the top three when we assessed the original coordinates (54.0% of all 113 targets). After energy minimization, the top three contained a match for 56 of 113 targets (49.6%, Table S3a,b). Selecting a close match proved harder than generating one.

To isolate the contribution of the area, we trained a control model on composition alone and generated fresh sets of 32 candidates with both models (Table S4). Adding the area reduced the median closest-candidate RMSD from 0.301 to 0.267 Å (mean paired reduction, 0.066 Å; $P = 0.0072$) and increased the fraction of targets matched within 0.5 Å from 58.4% (66 of 113) to 67.3% (76 of 113). Exchanging areas between isomers of the same formula degraded the median RMSD to 0.984 Å ($P < 10^{-4}$ for the paired difference in mean RMSD relative to the correct area).

The benefit of the area was most pronounced once candidates were relaxed by energy minimization using the message passing atomic cluster expansion (MACE) potential (*40*, *44*). Under area-guided generation, the lowest-energy candidate lay within 1 Å of the reference for 46.9% of test targets, compared with 31.0% using composition alone. Combining energy and area to select the top three candidates raised recovery from 49.6% to 54.9% (58.1% versus 55.8% across all 215 validation and test targets) and lowered the median error of the closest selected candidate from 1.009 to 0.869 Å; by contrast, ranking unrefined geometries solely by predicted area reversed this ordering on the 113 test targets (59.3% versus 68.1%; Table S4).

Across the validation and test sets, the median RMSD of the closest candidate was below 1 Å for 32 of 35 formulas (Fig. S5). The median absolute area error across the 215 structures was 1.19 $Å^2$. To assess sensitivity to uncertainty in the area, we repeated the calculation for the 113 test clusters with the same random seeds at each noise level. In this paired test, adding 3% Gaussian noise to the input area increased the median RMSD from 0.25 to 0.42 Å (Fig. S6).

Even when a candidate differs from the reference (Fig. S7), it may be lower in energy. We therefore compared their energies and examined how far the atoms moved during DFT optimization. For the four clusters in Fig. 2a, the displacements were 0.08–0.23 Å. The top-ranked candidate for $Au_3Cu_5^+$ differed from the reference by 0.68 Å, yet their calculated collision areas differed by only 0.16 $Å^2$ (99.39 and 99.23 $Å^2$). Its atoms moved by just 0.08 Å on optimization, and its energy was 462 meV lower than that of the reference.

We optimized the three highest-ranked candidates and the reference for each of 30 clusters under identical DFT conditions (*45–48*) (Fig. 2b and Table S5). For 23 clusters, at least one candidate had an energy at or below that of the reference (Fig. S8). The lowest of the three energies was no more than 0.10 eV above the reference for 27 clusters (90%) and no more than 27 meV above it for 25 (83%). The latter included 7 of 8 test and 18 of 22 validation structures. Nine of the 10 clusters with at least 12 atoms met this tighter threshold, all from the validation set.

Area2Atom generated 32 candidates in 1.2 s on one GPU. Minimizing their energies with MACE and simulating collisions for the eight lowest-energy structures took 3.4 min per cluster, and DFT refinement of the three highest-ranked candidates took a further 2.1 h on 32 processor cores (Fig. 2c). Extrapolating this rate to 200 structures gives an estimated 5.8 days per cluster.

Across the same 30 clusters, starting from 32 generated candidates outperformed blind searches initialized from random atomic arrangements (Table S6). Generated candidates converged more reliably (97.1% versus 87.4%) and required less than half as many relaxation steps (mean, 39.9 versus 88.5). Overall screening took 3.4 min per cluster for 32 generated structures, compared with 6.5 min for 32 random starts and 37.5 min for 200 random starts, while recovering a match within 1 Å among the top three candidates for 18, 14 and 16 clusters, respectively.

## Do two collision-area peaks imply two shapes?

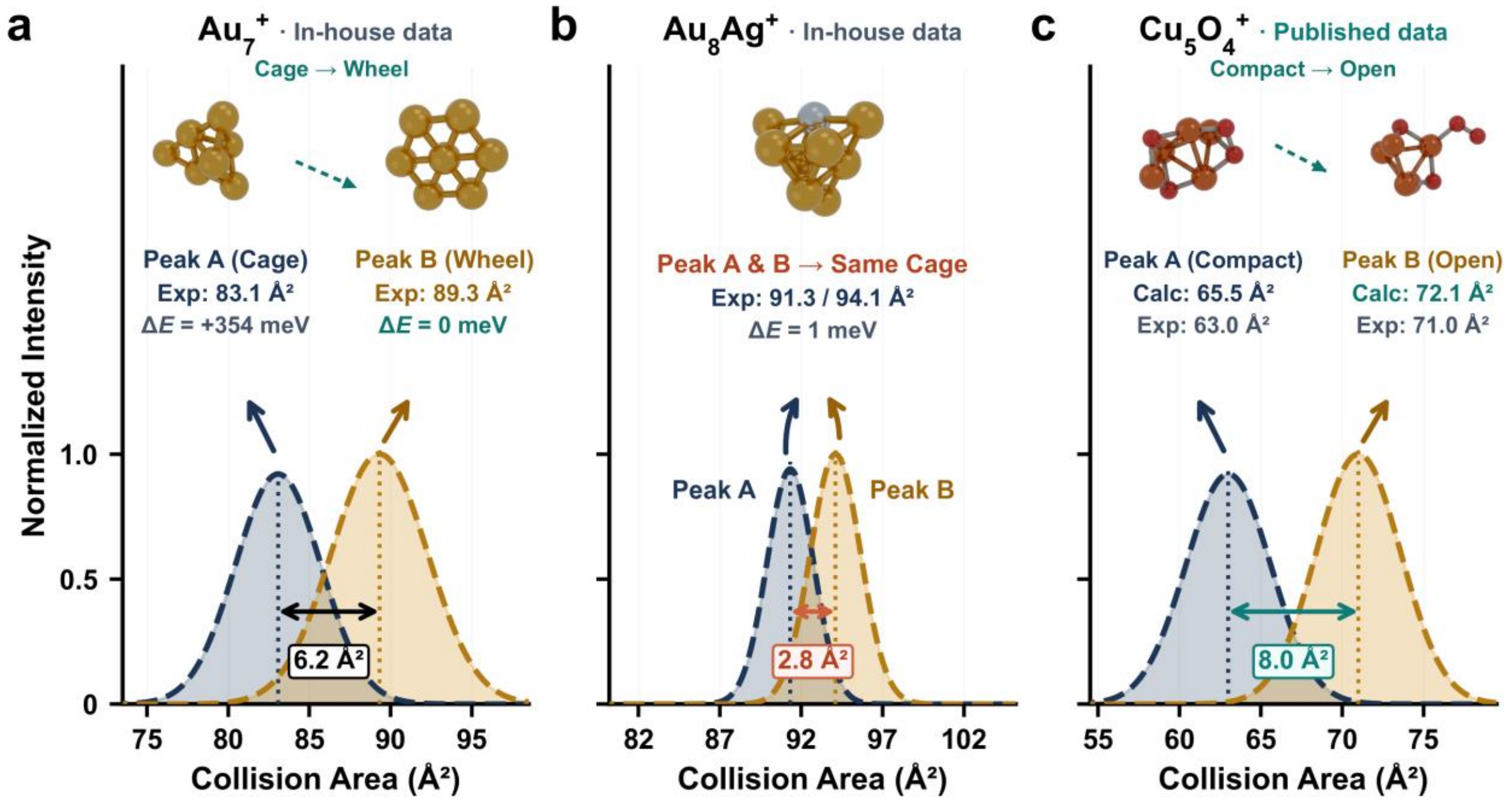

**Fig. 3 | Two collision-area peaks can suggest different shapes or a shared structural motif.** **a,** For $Au_7^+$, the smaller measured area favours a compact cage and the larger a planar wheel. The cage lies 354 meV above the wheel in the DFT calculation. Both assignments are tentative. **b,** For $Au_8Ag^+$, candidates for both peaks relax to the same cage motif and differ in energy by 1 meV. **c,** For $Cu_5O_4^+$, the two published peak positions favour compact and open structures. Arrows mark differences in measured area. Curves show normalized Gaussian profiles reconstructed from fitted centres and widths in **a** and **b**. The widths in **c** are illustrative (Methods, Figs. S9 and S10 and Table S7).

We next asked whether two collision-area peaks for ions of the same composition and charge pointed to different atomic arrangements. We applied the cluster model directly to nine peaks from our own measurements (*49*), using 17 other cluster ions to calibrate measured areas onto the calculated scale. Across the nine peaks, the median absolute difference between the calculated areas of the selected candidates and the calibrated targets was 0.84 Å$^2$ (Fig. S9).

For $Au_7^+$, the smaller measured area (83.1 Å$^2$) tentatively favoured a compact cage and the larger (89.3 Å$^2$) a planar wheel (Fig. 3a). Both structures retained their shapes on DFT optimization, with the wheel lower in energy by 354 meV. If the smaller peak arises from the cage, rapid cooling might have trapped it before it could rearrange into the wheel. For $Au_8Ag^+$, the candidates for the two more closely spaced peaks (91.3 and 94.1 Å$^2$) relaxed to the same cage motif and differed in energy by only 1 meV (Fig. 3b). These peaks could still arise from distinct arrangements within that motif.

For $Au_7^+$, the cage and wheel remained highest-ranked for their respective peaks in all 10,000 resamples under both calibrations (Table S7). This tests the ranking of a fixed set of eight candidates per peak. The common intercept cancels in the calibrated peak separation ($3.01 \pm 0.45$ $Å^2$ for the primary fit). However, the mean absolute errors when we left out each calibration composition in turn were comparable to this separation (3.41 and 2.59 $Å^2$). The measured peak widths at half maximum (6.2–7.0 $Å^2$) were also similar to the uncalibrated spacing (6.2 $Å^2$). Accordingly, both assignments remain tentative within the current calibration uncertainty.

We further tested generalization to independent measurements recorded in a different buffer gas (helium) for binary copper oxides absent from training, without using any copper oxide data for cross-gas conversion. For $Cu_5O_4^+$, the two peaks reported by Latif and colleagues (*50*) (63.0 and 71.0 $Å^2$) favoured compact and open structures with calculated collision areas of 65.5 and 72.1 $Å^2$, respectively (Fig. 3c), and the mean absolute error across all 17 copper oxide peaks was 1.31 $Å^2$ (Fig. S10).

Before refinement, the predicted $Au_7^+$ wheel differed by only 0.09 Å from the structure previously assigned from independent collision-area measurements (*51*) (Fig. S10a,c). Far-infrared spectra of argon-tagged $Au_7^+$ likewise support a planar framework (*52*), whereas the higher-energy compact cage suggested for the smaller measured peak remains a tentative assignment beyond the resolution of collision-area measurements alone.

## A collision area helps predict which atoms are bonded

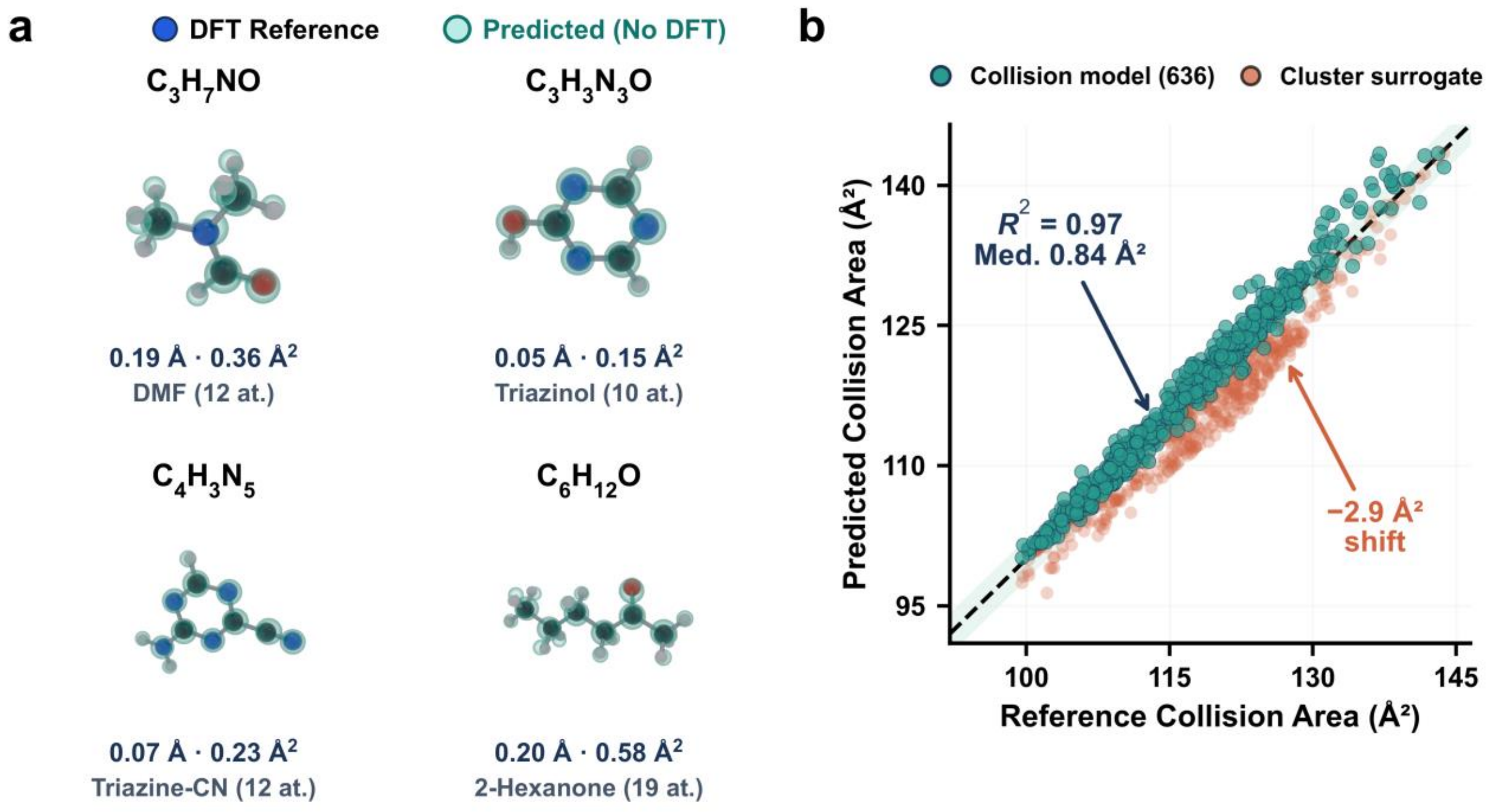

**Fig. 4 | Generated molecules reproduce the target collision areas. a,** Unrefined candidates (translucent teal) and reference geometries (solid spheres) for four molecules. Labels give coordinate and collision-area errors. **b,** Simulated areas (teal) versus target areas for 636 molecules ($R^2 = 0.97$, median absolute error, 0.84 $Å^2$). Simulations used a charge of +1. A predictor trained on clusters (orange) underestimates areas by 2.9 $Å^2$ on average. The diagonal marks equal areas.

Two molecules can have similar atomic positions yet differ in which atoms are bonded. To test whether the area helps recover these bonds, we trained a separate model with the same architecture on small molecules from the QM9 database (*41*) (Fig. 4a and Table S2). In the controlled comparison, we required an exact match to the reference bonding pattern, including any stereochemical labels (Table

S4). Among 20,128 candidates for the 629 molecules with assignable reference bonds, 917 (4.56%) matched when we supplied the formula and simulated area, compared with 350 (1.74%) when we supplied the formula alone. Supplying the correct area thus increased the frequency of matches per candidate by a factor of 2.62 (95% confidence interval, 2.23–3.06, $P < 10^{-4}$). Exchanging areas between isomers of the same formula reduced the match rate to 0.97%, below that obtained with the formula alone.

At least one of 32 candidates matched the reference bonding pattern for 46.2% of the 636 targets with the correct area (294 targets), 28.8% with the formula alone (183 targets) and 16.7% with an area from another isomer. Generating 128 candidates from the formula alone raised this fraction to 54.9% (349 of 636 targets). Selecting a close geometric match from the larger set proved harder. When we ranked candidates by predicted agreement with the target area, the top three included a structure within 1 Å for 43.2% of targets with 32 area-guided candidates, compared with 28.3% and 22.3% for 32 and 128 candidates generated from the formula alone, respectively (Table S4).

In the main benchmark, we generated a separate set of candidates, compared bonding patterns without stereochemical labels and ranked candidates by valence and energy (Table S3a). Of 636 molecules spanning 60 test formulas, 90.6% had a match within 1 Å among 32 candidates and 50.5% among the top three. The closest candidates had a median RMSD of 0.60 Å and a median bond similarity of 0.81 on a scale from 0 to 1 (Fig. S11). The target bonding pattern appeared among 32 candidates for 334 of 629 evaluable targets (53.1%) and among the top three for 127 (20.2%). Of 20,352 candidates, 99.4% had no atomic overlaps and 82.8% passed valence checks (*53*), and 84 of 90 DFT optimizations across 30 molecules converged (Fig. S12).

For molecular candidates, the median absolute difference between simulated and target areas was 0.84 $Å^2$, whereas an area predictor trained solely on clusters underestimated molecular areas by 2.9 $Å^2$ on average (mean absolute error, 3.06 $Å^2$; Fig. 4b). These molecular benchmarks used neutral QM9 geometries with a unit charge assigned only during collision simulation.

## Varying the area at fixed composition

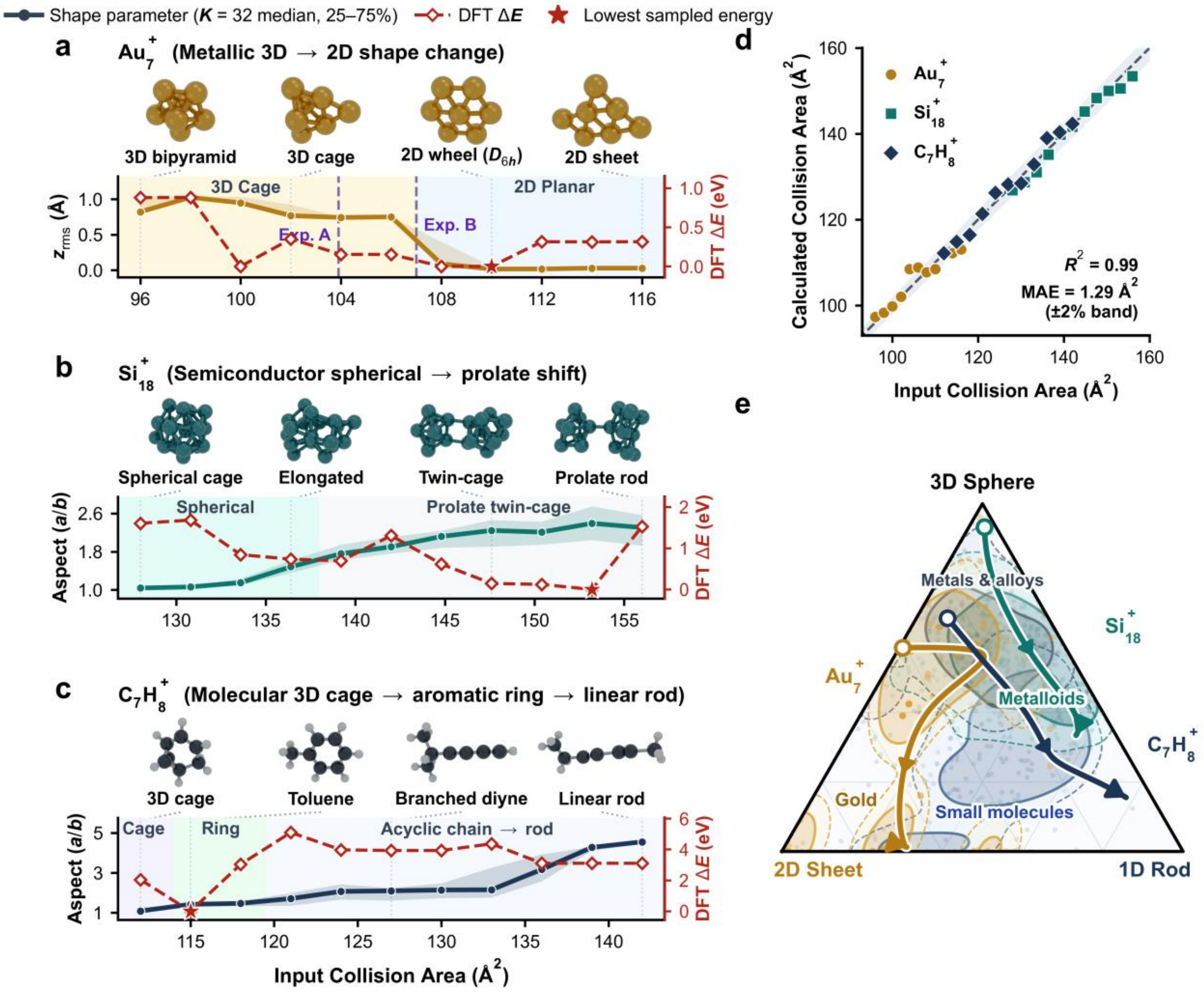

**Fig. 5 | Larger prescribed areas favour flatter gold clusters, longer silicon clusters and more open carbon frameworks.** **a–c,** For each formula, we generated 32 candidates independently at each of 11 areas. Examples share a scale within each panel. Lines and bands show medians and interquartile ranges of thickness $z_{rms}$ for $Au_7^+$ (**a**) or aspect ratio $a/b$ for $Si_{18}^+$ (**b**) and $C_7H_8^+$ (**c**) before refinement. Diamonds show relative DFT energies after optimization and stars mark minima. Dashed lines in **a** mark calibrated measurements. **d,** Calculated and prescribed areas for 33 representatives ($R^2$ = 0.99). **e,** Shape distributions of 8,092 reference structures. Arrows trace median shapes in **a–c** from the smallest area (open circles) to the largest.

A larger collision area could reflect a flatter structure, a longer one or a change in which atoms are bonded. To distinguish these possibilities, we varied the prescribed area independently for each of three formulas (Fig. 5a–c). For $Au_7^+$, the median thickness perpendicular to the cluster plane fell from a maximum of 1.03 Å to 0.02 Å as planar structures, including the wheel (*51*), became more common (Fig. 5a). The planar fraction rose from zero at 96–104 $Å^2$ to 65.6% at 108 $Å^2$ (Table S7). For $Si_{18}^+$, the ratio of the longest to the intermediate width rose from 1.04 to a maximum of 2.39 (Fig. 5b), consistent with the elongated silicon clusters reported previously (*11*). For $C_7H_8^+$, the representative structures ranged from compact cages through a ring with the connectivity of toluene to open chains. The aspect ratio reached 4.55 (Fig. 5c).

Across 33 representative structures, the mean absolute difference between calculated and prescribed areas was 1.29 $Å^2$ (Fig. 5d). In metal clusters, flattening and elongation can affect how electrons move collectively (*54*). To compare shapes across compositions, we used the widths along three perpendicular axes to place 8,092 reference structures spanning 50 elements on a triangular map (Fig. 5e). Compact, flat and elongated structures lie near different corners. The distributions overlapped, but 39.8% of the 88 pure gold clusters fell in the sheet-like region compared with 2.0% of the 1,733 metalloid clusters. These differences suggest that composition restricts the ways in which atoms can accommodate a larger area. The curves connect independently generated sets of structures and do not trace physical transitions.

## Discussion and conclusion

Our results show that, once chemical composition is known, a single global geometric observable carries far more local structural information than dimensional counting alone would suggest. Because chemical bonding confines each element class to a narrow geometric manifold, a collision area can directly guide atom placement before any bonds are specified—recovering geometries within 1 Å for over 90% of unseen clusters and small molecules (median error, 0.28 Å for clusters). Conditioning generation on the area increases exact molecular connectivity recovery 2.6-fold—whereas swapping areas between isomers degrades recovery below that of composition alone—and compresses blind quantum-chemical cluster searches by an order of magnitude, matching or improving on reference DFT energies for 23 of 30 evaluated clusters. Generating an ensemble within the experimental area window further captures both lower-energy isomers hidden beneath nearly identical areas and distinct structural populations resolved across multiple measured peaks, reproducing experimental areas to ~1 $Å^2$ even for chemical families absent from training.

These experimentally grounded structures enable direct tests of how atomic arrangement governs reactivity at fixed composition and charge. Isolating coexisting structural populations—such as compact and planar isomers—and measuring their reaction kinetics disentangles the role of three-dimensional geometry, while comparing species before and after surface deposition or attachment to a partner reveals whether reactive sites are inherited from the native state or formed during assembly. Sweeping the prescribed area at fixed composition further identifies which bonding-allowed motifs expose desired sites for bottom-up assembly. More broadly, embedding sparse global observables directly into symmetry-preserving generative models converts measurements long restricted to post-hoc verification into active engines for atomic structure determination across chemistry, nanoscience and materials design.

# Methods

## Dividing the reference structures by formula

The initial collection contained 8,286 DFT-optimized structures spanning 50 elements and 3–22 atoms (Fig. 1b,c and Table S2). Of these, 4,191 were clusters spanning 48 elements and 359 formulas. We excluded one training structure because severe spin contamination made its electronic state unreliable. The remaining 4,190 clusters comprised 3,975 training structures (324 formulas), 102 validation structures (18 formulas) and 113 test structures (17 formulas). We grouped structures by formula regardless of charge, keeping neutral and charged forms of the same composition in the same set.

We compiled the 4,191 cluster structures from the Quantum Cluster Database (*55*) and in-house DFT calculations. The 2,081 neutral clusters (S, Sb, Se, Si, Sr, Te and Tl) were optimized at the PBE0/SDD-D3BJ level. Of the 2,110 singly charged cations, 833 were optimized at PBE0/def2-TZVP. The remaining 1,277 came from earlier calculations using revTPSS/SDD or PBE0 with LANL2DZ, 6-31G(d), SDD, GENECP or 6-311+G(d,p) basis sets, most with def2-TZVP single-point energies. Each reference retained its converged spin multiplicity (1,971 singlets, 1,322 doublets, 551 triplets, 144 quartets, 131 quintets and 72 higher-spin states). The dataset records the functional, charge and spin for each structure. The original calculations used different levels of theory and did not all include vibrational frequency checks. For the energy comparisons in Fig. 2b and Table S5, we therefore reoptimized each reference and its candidates using the same ORCA protocol, charge and spin multiplicity.

We used 4,095 equilibrium structures from the QM9 database (*41*) containing 10–22 atoms drawn from C, H, N and O. Before inspecting or calculating areas, we assigned each canonical formula to a set by SHA-256 hashing. The training set contained 3,019 structures (264 formulas), the validation set 440 (40 formulas) and the test set 636 (60 formulas). We used 100 validation structures to select model settings and held 340 in reserve. The final collection contained 8,285 structures across 723 formulas (Data 1). We calculated normalization statistics separately for each training set and stored them with the model weights. For both datasets, we calculated reference areas in nitrogen at 298 K using the trajectory method in the Ion Mobility Spectrometry Suite (IMoS) (*17*, *18*), version 1.12. To compare all structures on the same scale, we placed a charge of +1 at the geometric centre in each collision simulation and recorded the original DFT charge separately.

## Model architecture and spatial symmetry

Area2Atom uses an E(3)-equivariant network with 4,030,491 parameters implemented in e3nn (*32*, *33*) (Fig. S1). We centre the atomic coordinates by subtracting their mean position and normalize them as $x_n = x / c_0$, where $c_0 = 2.5$ Å. Centring removes dependence on translation. Equivariance ensures that the predicted displacements rotate or reflect with the input coordinates. The model receives no explicit information about charge or spin multiplicity. Mirror images have the same collision area in an achiral gas.

The network comprises five equivariant message-passing blocks. Element identities initialize the scalar channels of the hidden node features, which in e3nn notation transform as 52×0e + 20×1o + 8×1e + 10×2e (186 dimensions per atom). In each block, we recompute edge features from the current atomic coordinates. We encode edge directions using spherical harmonics up to degree $l_{max} = 2$ and expand interatomic distances in 48 Gaussian radial basis functions. Of these, 36 span 1–6 Å and 12 span 6–15 Å, with a smooth cosine cutoff. Each block receives a log-sinusoidal encoding of flow time and two standardized quantities derived from the same collision area. These are the area $\Omega$ and its scaled value $\Omega/N^{2/3}$, where $N$ is the number of atoms. We use these inputs to scale and shift scalar channels and to gate higher-order channels multiplicatively.

Each block updates the atomic features by distance-dependent tensor-product message passing, equivariant pre-normalization and gated self-contraction ($v = 2$). It then adds a correction to the coordinates. The output layer predicts a centred structure $\hat{x}_0$ that defines the velocity field $v(x_t, t) = (x_t - \hat{x}_0) / t$. During training, we replace the area embedding with a learned null embedding with probability 0.15.

## Alignment and training

We pair each normalized equilibrium structure $x_0$ with a centred Gaussian cloud $\varepsilon$ drawn from a standard normal distribution. We draw the flow time $t$ from a logit-normal distribution (*56*) mapped to [0.002, 0.998]. Before interpolation, we align $x_0$ to $\varepsilon$ by rotating the structure and permuting atoms of the same element ($SO(3) \times S_N(Z)$). We combine principal-axis alignment, exact within-element assignment by the Jonker–Volgenant algorithm (*43*) and a Kabsch rotation (*29*, *30*, *42*) with determinant +1. These rotations preserve handedness during alignment.

For the aligned target $x_0^*$, we interpolate according to $x_t = (1 - t)x_0^* + t\varepsilon$ and minimize the per-structure loss

$$L = \min(1 / t^2, 10)\,(1 / N) \sum_{i=1}^{N} \|\hat{x}_{0,i} - x_{0,i}^*\|^2 + 2(1 - t)^2 L_{rep}$$

where $N$ is the number of atoms and the short-range repulsion loss is $L_{rep} = (1 / N) \sum_{i < j} \max(0, r_0 - d_{ij})^2$, with predicted interatomic distance $d_{ij} = c_0 \|\hat{x}_{0,i} - \hat{x}_{0,j}\|$ and cutoff $r_0 = 0.8$ Å.

We trained separate cluster and molecular models for 800 epochs using the same architecture and uniform sample weights. We used AdamW with a learning rate of $3 \times 10^{-4}$, a batch size of 32, a 20-epoch linear warm-up, cosine decay and an exponential moving average (EMA) of the weights with decay 0.999. Training on a single GPU took 10.1 h for the cluster model and 8.3 h for the molecular model (Table S8). Validation loss for the unaveraged weights reached its minimum at epoch 290 for clusters and epoch 580 for molecules and remained close to these minima through epoch 800 (Figs. S13a and S12a, respectively, and Table S8). We used the epoch-800 EMA weights for all main evaluations to avoid further selection on validation loss. As training continued with cosine decay and weight averaging, the number of overlaps among 510 unperturbed cluster candidates in the validation set fell from 10 to 6.

To compare the three alignment procedures (Fig. S3a,b), we trained otherwise identical networks for 1,000 steps on 32 clusters of 4–18 atoms with a fixed seed, a batch size of 32 and a learning rate of $10^{-3}$. We evaluated velocity errors over $t \in [0.05, 0.95]$ and coordinate reconstruction after 40 integration steps with three draws per cluster. Longer runs used 4,000–8,000 steps without alignment and 2,500 steps with alignment.

## Stochastic sampling in 40 integration steps

We use 40 integration steps on the time grid $t_k = (1 - k / 40)^{1.5}$. For $t_k \geq 0.08$, we introduce a random perturbation inspired by denoising diffusion implicit models (*35*). Each update takes the form $x_{k+1} = (1 - t_{k+1})\hat{x}_0 + t_{k+1}[(1 - \gamma_k^2)^{1/2}\hat{\varepsilon} + \gamma_k z]$, where $\hat{\varepsilon} = (x_k - (1 - t_k)\hat{x}_0) / t_k$, $\gamma_k = \min(\eta[1 - (t_{k+1}/t_k)^2]^{1/2}, 0.999)$ and $z$ is centred Gaussian noise. For $t_k < 0.08$, we switch to the deterministic second-order Heun solver (*36*). At step 40, we predict $x = \hat{x}_0(x, t_{39})$ and rescale by $c_0 = 2.5$ Å.

We chose $\eta = 0.35$ using the 102 validation clusters and set the guidance scale to 1.0 (Fig. S4b). Generation took about 0.04 s per candidate, or 1.2 s for 32 candidates on a single GPU (Fig. S13b–d and Table S8). Sampling frequencies do not estimate equilibrium populations. To count overlaps without perturbations ($\eta = 0$), we examined 3,060 validation candidates generated from six checkpoints (Fig. S3c). These comprised the best and final checkpoints from each of three training procedures using uniform weights, Boltzmann reweighting or fine-tuning on cations.

## Candidate selection and evaluation

**Geometry and connectivity.** We measured RMSD after rotation and matching of atoms of the same element. We enumerated permutations exactly when there were at most 5,040 and used deterministic alignment from multiple starting points for larger sets. We assigned a bond if the distance between two atoms was below 1.25 times the sum of their covalent radii. For aligned structures, we calculated the Jaccard similarity as the number of bonds shared by both structures divided by the number present in either structure. We also calculated the mean error in the number of neighbours per atom. We estimated 95% confidence intervals using 10,000 hierarchical bootstrap draws grouped by the 17 cluster or 60 molecular formulas (Table S3).

**Coverage and ranking.** Coverage is the fraction of targets for which at least one candidate meets the stated threshold against a known reference. For ranking, we withheld the reference geometry until after selection. We counted a target as recovered among the top three if any of the three highest-ranked candidates met the threshold. We report both the fraction of individual targets recovered and the unweighted mean of the recovery rates across formulas. Table S3a distinguishes coordinates before and after energy minimization. Table S3b lists results by cluster formula.

**Cluster screening.** We relaxed 32 candidates per target using the MACE-MPA-0 potential (*40*, *44*) on a GPU with the L-BFGS optimizer. We stopped when the maximum force fell below 0.03 eV $Å^{-1}$ or after 250 steps. We retained the eight lowest-energy candidates and calculated their collision areas using IMoS (*17*, *18*) (version 1.12) in nitrogen at 298 K and 101,325 Pa. We used the TMLJ 4–6–12 potential combining ion-induced dipole and Lennard-Jones interactions, a charge of +1, three orientations, $10^6$ gas molecules per orientation and seed 13. Across 100 clusters, the median standard deviation over three seeds was 0.44 $Å^2$ (0.40%, Fig. S2c).

We selected the three candidates with the lowest values of $\Delta E / (0.10 \text{ eV}) + (\Omega_{IMoS} - \Omega_{obs})^2 / (2 \times 1.5^2 \text{ Å}^4)$. Here $\Delta E$ is the MACE-MPA-0 energy relative to the lowest energy among the relaxed candidates, $\Omega_{IMoS}$ is the calculated collision area and $\Omega_{obs}$ is the target area. The DFT comparison in Fig. 2b uses a separate database structure as the energy reference.

**Quantum-chemical assessment.** We selected 30 targets from 13 formulas by cycling through groups defined by size (up to 8, 9–11 or at least 12 atoms), chemical class and spin class with seed 20260531. The panel contained 22 validation and 8 test structures (Table S5). We optimized each reference and its three selected candidates in ORCA (*45*) (version 6.1.1) at the PBE/def2-SVP level (*46*, *48*) and calculated single-point energies at the PBE0/def2-TZVP level (*47*, *48*). We used RI-J with def2/J, scalar-relativistic def2 effective core potentials for heavy elements and unrestricted Kohn–Sham calculations for open-shell doublets, triplets and quintets. Charge, multiplicity and electronic structure settings were identical for each target and its candidates. All 90 candidate optimizations met the force criterion. We did not calculate vibrational frequencies for every structure, so some stationary points could be saddle points.

**Controls for collision area.** We trained models on composition alone with the same architecture, data partitions, seeds and 800-epoch schedules as the corresponding models trained with the collision area. We withheld the area throughout training and sampling (cfg = 0.0). In a second control, we exchanged areas between isomers of the same formula and supplied them to models trained with the area. We generated 32 candidates per target for each comparison and 128 for an additional test with composition alone. The draws in Table S4 used seed keys rank1_paired and comp_only, distinct from those in the main benchmark (Table S3a).

For both clusters and molecules, we ranked unrefined candidates by the absolute difference between the area predicted by a separate model and the target area, $|\Omega_{surr} - \Omega_{obs}|$. For clusters, we also ranked candidates by energy and area after MACE-MPA-0 relaxation. For molecules, we compared canonical SMILES strings, which encode molecular bonds, retaining stereochemical labels (isomericSmiles=True). We used paired bootstrap resampling by formula (10,000 draws, seed 20261218) with two-sided $P = 2 \times \min[P(\Delta \le 0), P(\Delta \ge 0)]$, where $\Delta$ denotes the difference between methods. We counted ties in both tails and report $P < 10^{-4}$ when no draw changed sign (Table S4).

**Timing and random starts.** With one worker on a single GPU (Table S8), generation took 1.2 s per target. Energy minimization took 170.5 s for 32 generated candidates, 354.3 s for 32 random starts and 2,214.1 s for 200 random starts. IMoS simulations for the eight lowest-energy structures added 35.5 s on a local central processing unit (CPU) in each case. Screening therefore took 206, 390 and 2,250 s per target, respectively (Fig. 2c and Table S6). These times exclude generation and DFT refinement. Refining three candidates by DFT took 2.1 h on 32 CPU cores. We extrapolated this time linearly to 200 structures.

For the four-worker comparison across 30 targets (Table S6), we placed atoms randomly at least 1.8 Å apart (seed 20261217) and applied the same MACE-MPA-0 protocol to all starting structures. GPU relaxation alone took 1,279 s for 32 generated candidates per target, 2,657 s for 32 random starts and 16,813 s for 200 random starts. These times exclude generation and collision calculations. All 240 IMoS calculations for the eight lowest-energy random-start candidates per target converged. The mean absolute difference between the predicted and simulated areas was 0.81 $Å^2$.

**Molecular structures.** We used neutral QM9 geometries and assigned a charge of +1 only in the collision calculation to apply the same ion–gas interaction model. We inferred bonds and checked valence at charge zero with RDKit (*53*) for the references and 20,352 unrelaxed candidates. In the main benchmark (Table S3a), we compared canonical SMILES strings without stereochemical labels (isomericSmiles=False). Bond assignment failed for seven references. We report recovery for the 629 evaluable targets and for all 636 targets, counting those seven as failures. We ranked candidates by whether they passed the valence checks and by their energy from the Merck molecular force field (MMFF94). The separate area predictor in Fig. 4b combined three graph neural networks trained with different seeds solely on clusters. Its mean absolute error on clusters was 1.06 $Å^2$.

## Measurements and calibration across gases

We measured positively charged clusters of gold and its alloys with silver or copper in nitrogen by differential mobility analysis coupled to mass spectrometry (*49*). We report peak centres and full widths at half maximum as means ± s.d. of five independent measurements (*49*). The standard deviation of each fitted peak centre (for example, 0.05 $Å^2$ for $Au_7^+$) describes repeatability across runs. It excludes systematic uncertainty from the choice of baseline or the fit of two Gaussian components. The widths of the individual peaks were 6.19 and 6.97 $Å^2$ for $Au_7^+$. Our conference report describes the raw mobility traces and two-component fits (*49*). For Fig. 3a,b we reconstructed Gaussian components from the fitted centres and widths and normalized their heights. Latif and colleagues (*50*) reported peak positions for $Cu_5O_4^+$ in helium (63.0 and 71.0 $Å^2$) without tabulating widths. Figure 3c therefore shows illustrative Gaussian profiles ($\sigma = 2.6$ $Å^2$) centred at those positions.

We used 17 calibration ions from the training set to relate the measured area $\Omega_{DMA}$ to the calculated area $\Omega_{IMoS}$ in nitrogen (*16*). Using the lowest-energy reference for each composition gave $\Omega_{IMoS} = 0.490\ \Omega_{DMA} + 63.24\ Å^2$ ($R^2 = 0.68$). Using the median training area for each formula gave $\Omega_{IMoS} = 0.546\ \Omega_{DMA} + 59.07\ Å^2$ ($R^2 = 0.78$). Figure S9 and Table S7 report the fit errors and the errors obtained by leaving out one composition at a time.

We applied both calibrations to nine peaks excluded from fitting. For each calibration we resampled the 17 ions and varied the experimental peak centres in 10,000 bootstrap draws (seed 42). We rescored the same eight candidates for each peak. For $Au_7^+$, the calibrated peak separation was 3.01 ± 0.45 $Å^2$ for the first fit and 3.40 ± 0.32 $Å^2$ for the second (mean ± s.d.). The common intercept cancels in each paired difference. These draws account for variation in peak centres between runs and covariance of the fitted calibration parameters. They exclude errors in resolving overlapping peaks and systematic differences between compositions. To estimate the error for a new composition, we left each composition out of the calibration in turn. The mean absolute errors were 3.41 and 2.59 $Å^2$ for the two fits (Table S7). We separately generated fresh sets of 32 candidates at each input area from 96 to 116 $Å^2$ (Fig. 5a and Table S7).

For published room-temperature helium measurements (*51*, *57*), we fitted a linear conversion using 10 training cations ($R^2 = 0.84$) and applied it to $Au_7^+$ and $AuAg_2^+$. For the 17 copper oxide peaks measured by Latif and colleagues (*50*) in helium at 180 K, we used simulations of 16 training clusters to convert the areas to the nitrogen scale at 298 K ($R^2 = 0.94$). We then recalculated areas for the selected structures in helium at 180 K using published Cu–He and O–He Lennard-Jones parameters (Fig. S10).

## Varying the input area at fixed composition

We chose 11 equally spaced input areas for each of $Au_7^+$ (96–116 $Å^2$), $Si_{18}^+$ (128–156 $Å^2$) and $C_7H_8^+$ (112–142 $Å^2$). At each area we generated 32 candidates independently with fixed weights, 40 steps and $\eta = 0.35$. From the unrelaxed coordinates we computed medians and interquartile ranges for out-of-plane thickness $z_{rms}$, radius of gyration $R_g$ and principal-axis aspect ratio $a/b$.

For the shape map (Fig. 5e), we used all 8,092 DFT reference structures with at least six atoms, spanning 50 elements. We calculated the widths along the principal axes, $s_1 \geq s_2 \geq s_3$, as the square roots of the eigenvalues of the atomic gyration tensor. We placed each structure on a triangular diagram using the coordinates $c_{1D} = (s_1 - s_2)/s_1$, $c_{2D} = (s_2 - s_3)/s_1$ and $c_{3D} = s_3/s_1$. These coordinates sum to one and describe the contributions of rod-like, sheet-like and compact shapes, respectively.

We plotted two levels of Gaussian kernel density contours for each of four groups. Of the 2,176 elemental-metal, alloy and oxide clusters, 64.7% had $c_{3D} > 0.5$ (62.6% for elemental metals, 79.4% for coinage alloys and 57.6% for oxides). We plotted the 88 pure gold clusters separately and classified structures with $c_{2D} > 0.5$ as sheet-like. This criterion included 39.8% of the gold clusters and 2.0% of the 1,733 metalloid clusters. Of the 4,095 small molecules, 84.3% had $c_{3D} \leq 0.5$. For each formula, we fitted a smooth spline through the 11 median coordinates, holding the endpoints fixed.

For each cluster formula and input area, we selected the structure with the lowest MACE-MPA-0 energy in the most common shape class. For $C_7H_8^+$, we generated candidates with the molecular model, identified the most common ring class and selected the most frequent closed-shell connectivity in that class that passed RDKit valence checks. We calculated collision areas for all 33 representatives at charge +1 in nitrogen at 298 K using IMoS version 1.12. We optimized all 33 cationic structures in ORCA version 6.1.1 at the PBE/def2-SVP level and calculated single-point energies at the PBE0/def2-TZVP level. We used unrestricted Kohn–Sham doublets for $Si_{18}^+$ and $C_7H_8^+$. For the 11 $C_7H_8^+$ structures, $\langle S^2 \rangle$ ranged from 0.756 to 0.774.

## Declarations and availability

**Data availability.** Data 1 lists the allocation of all 723 formulas to the training, validation and test sets. The source data for Figs. 1–5 and Figs. S1–S13, the experimental nitrogen collision areas, pretrained model checkpoints, curated cluster coordinates, the 4,095-molecule benchmark and the structures used in the DFT assessment are publicly available on Zenodo at https://doi.org/10.5281/zenodo.25468979 (all-versions DOI: https://doi.org/10.5281/zenodo.25468978). Helium measurements are available in the original publications (*50*, *51*, *57*). Cluster reference structures were compiled from the Quantum Cluster Database (*55*) and in-house DFT calculations. Small-molecule reference structures are from the QM9 database (*41*).

**Code availability.** The Area2Atom code for training, generation, alignment and evaluation is publicly available under the MIT licence on GitHub at https://github.com/hanyaochen22/Area2Atom (release v1.0.1) and archived on Zenodo at https://doi.org/10.5281/zenodo.25469348 (all-versions DOI: https://doi.org/10.5281/zenodo.25469347).

**Acknowledgements.** This work was supported by the National Natural Science Foundation of China (92680134, 12574246, and 92261102), the Science and Technology Commission of Shanghai Municipality (25JD1402900), funds from Zhangjiang Laboratory (TW25012-4) and the Operating Funds of the Institute of Artificial Intelligence, Hefei Comprehensive National Science Center (22KT004). Computational resources were provided by the HPC Platform of ShanghaiTech University. We also thank Prof. Haicheng Yi for insightful discussions on modification of the model.

**Author contributions.** Y.H. and J.F. conceived the project, designed the study and constructed the Area2Atom framework. Q.D. constructed and curated the reference structure database. J.M. and L.H. refined and validated the model framework. J.K., Y.Y. and T.S. contributed to data analysis, validation and discussions. Y.H. developed and trained the models, implemented the alignment and sampling algorithms, simulated collisions, performed the quantum-chemical calculations, varied the input areas at fixed composition and prepared the figures. Y.H. and J.F. wrote the manuscript with input from all authors. J.F. supervised the project.

**Competing interests.** The authors declare no competing interests.

**Additional information.** The accompanying files contain Figs. S1–S13, Tables S1–S8 and Data 1. Correspondence and requests for materials should be addressed to Jicheng Feng, Qiuying Du or Lixin He.

**SUPPLEMENTARY INFORMATION**

# Atomic structures from composition and collision area

Yaochen Han[1], Jinming Mu[2], Jiehao Kou[1], Yuxiang Yin[1], Tianxiang Sun[1], Lixin He[2,3]*, Qiuying Du[4]* & Jicheng Feng[1]*

[1]*State Key Laboratory of Quantum Functional Materials, School of Physical Science and Technology, ShanghaiTech University, Shanghai 201210, China.*

[2]*Anhui Province Key Laboratory of Quantum Network, University of Science and Technology of China, Hefei 230026, China.*

[3]*Institute of Artificial Intelligence, Hefei Comprehensive National Science Center, Hefei 230088, China.*

[4]*College of Physics and Electronic Information, Inner Mongolia Key Laboratory of Applied Condensed Matter Physics, Inner Mongolia Normal University, Hohhot 010022, China.*

*Correspondence to Jicheng Feng (fengjch@shanghaitech.edu.cn), Qiuying Du (20220010@imnu.edu.cn) and Lixin He (helx@ustc.edu.cn).

## Contents

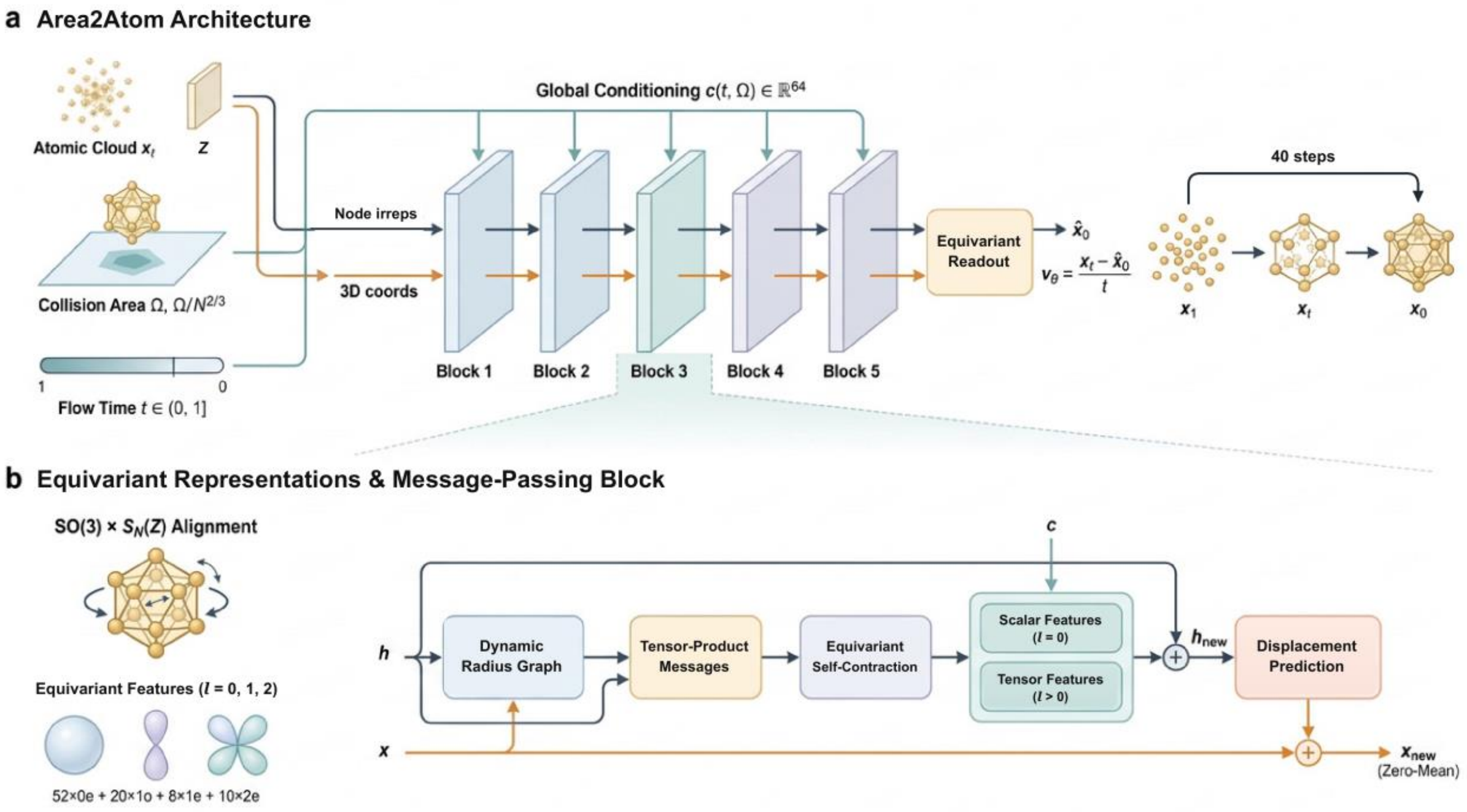

**Supplementary Fig. S1 | Area2Atom E(3)-equivariant architecture and message-passing block.** a, Area2Atom architecture (4.03M parameters). Centred atomic coordinates ($x_t$) and embedded element identities ($Z$) initialize parallel 186-dimensional node-irreps ($h$) and 3D coordinate ($x$) streams across five stacked E(3)-equivariant blocks. Standardized collision area $\Omega$, shape-normalized $\Omega/N^{2/3}$ (with 15% dropout to a learned null embedding during training) and flow time $t \in (0, 1]$ form a 64-dimensional global conditioning vector $c(t, \Omega)$ shared by all five blocks. An equivariant readout head (186 → 1×1o vector) predicts the clean structure $\hat{x}_0$ and velocity field $v_\theta = (x_t - \hat{x}_0) / t$, integrated over 40 steps from a Gaussian cloud ($x_1$) to an equilibrium candidate ($x_0$) using early stochastic perturbation ($\eta = 0.35$ for $t_k \geq 0.08$) followed by deterministic second-order Heun steps ($t_k < 0.08$; 0.04 s per candidate, 1.2 s for 32 candidates on one GPU). b, Equivariant representations and message-passing block. Left, $SO(3) \times S_N(Z)$ rotational and within-element permutation alignment during training (top) and equivariant feature channels spanning angular orders $l = 0, 1, 2$ (52×0e + 20×1o + 8×1e + 10×2e; bottom). Right, internal block dataflow: a dynamic radius graph (15 Å cutoff, 48 cosine-enveloped Gaussian radial basis functions and spherical harmonics $Y_l^m$ up to $l = 2$); distance-dependent tensor-product messages aggregated over neighbouring atoms; gated equivariant self-contraction ($v = 2$, with internal pre-normalization for stability); nonlinear activation and conditional modulation by $c$ across scalar features ($l = 0$, SiLU nonlinearity plus conditional scale and shift) and tensor features ($l > 0$, equivariant magnitude nonlinearity plus conditional gating) combined with a residual skip connection to yield $h_{new}$; and equivariant displacement prediction adding $\Delta x$ to yield zero-centroid $x_{new}$.

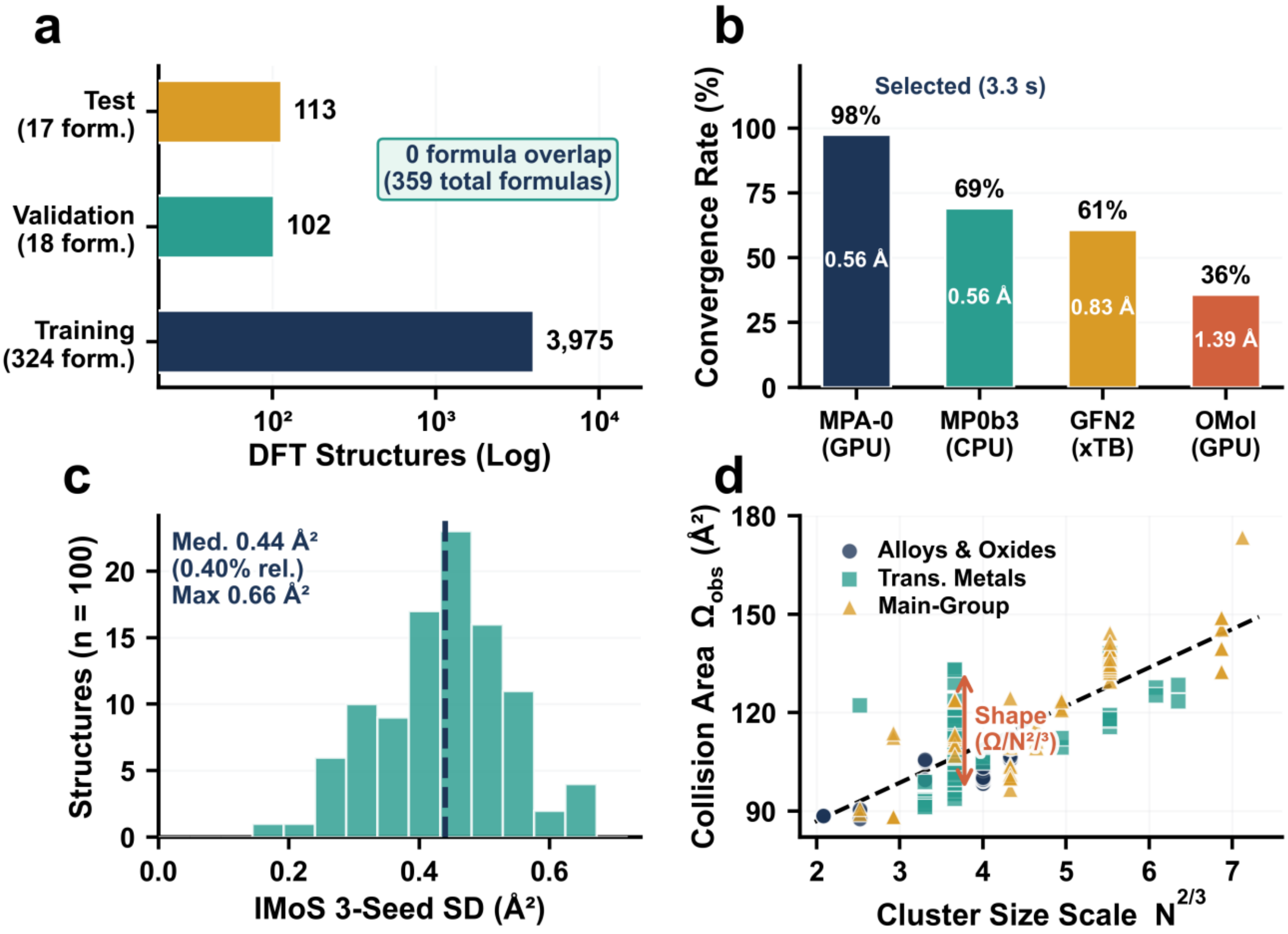

**Supplementary Fig. S2 | Cluster dataset partitions, force-field selection, IMoS repeatability and compactness scaling.** a, Composition-separated cluster splits (3,975 training / 102 validation / 113 independent test across 359 formulas; zero formula overlap). b, Interatomic-potential benchmark selecting GPU MACE-MPA-0 (98% convergence, 0.56 Å median relaxation drift). c, IMoS v1.12 three-seed stochastic standard deviation across 100 clusters (median 0.44 $Å^2$, 0.40%). d, Collision area versus $N^{2/3}$ illustrating the dimensionless shape channel $\Omega/N^{2/3}$.

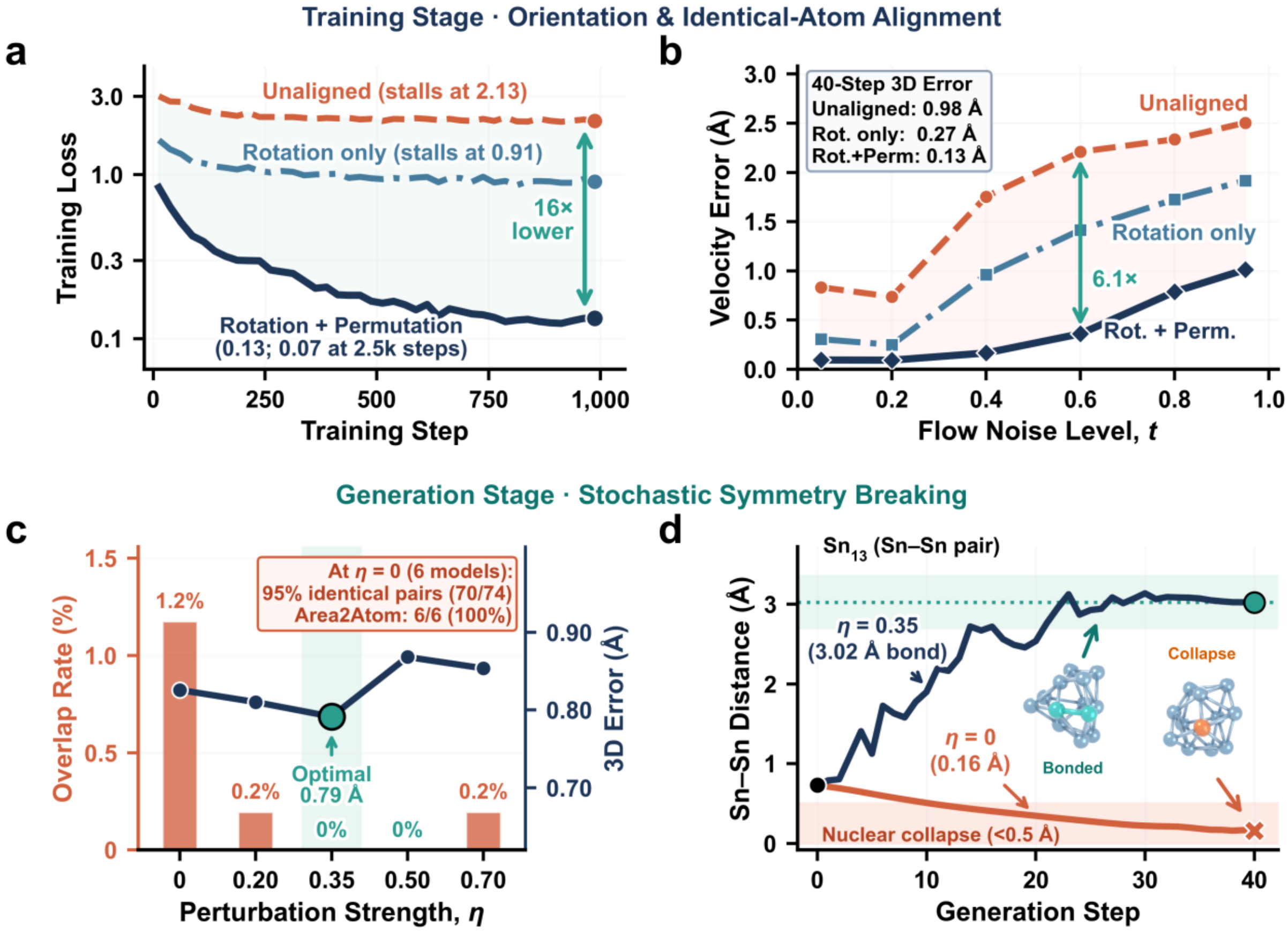

**Supplementary Fig. S3 | Aligning equivalent structures reduces errors, and small displacements reduce atomic overlaps.** a, Training error for 32 clusters of 4–18 atoms with no alignment, rotation alone or rotation combined with matching atoms of the same element. b, Error in predicted movements as a function of the noise level $t$. The inset gives coordinate errors after 40 steps. c, Fraction of candidates with atoms closer than 0.5 Å (bars) and median error of the closest of five candidates (line) for 102 validation clusters at each perturbation strength $\eta$. The inset counts overlaps across six model checkpoints. d, Separation of two tin atoms in $Sn_{13}$ during generation from the same starting positions with and without random perturbations.

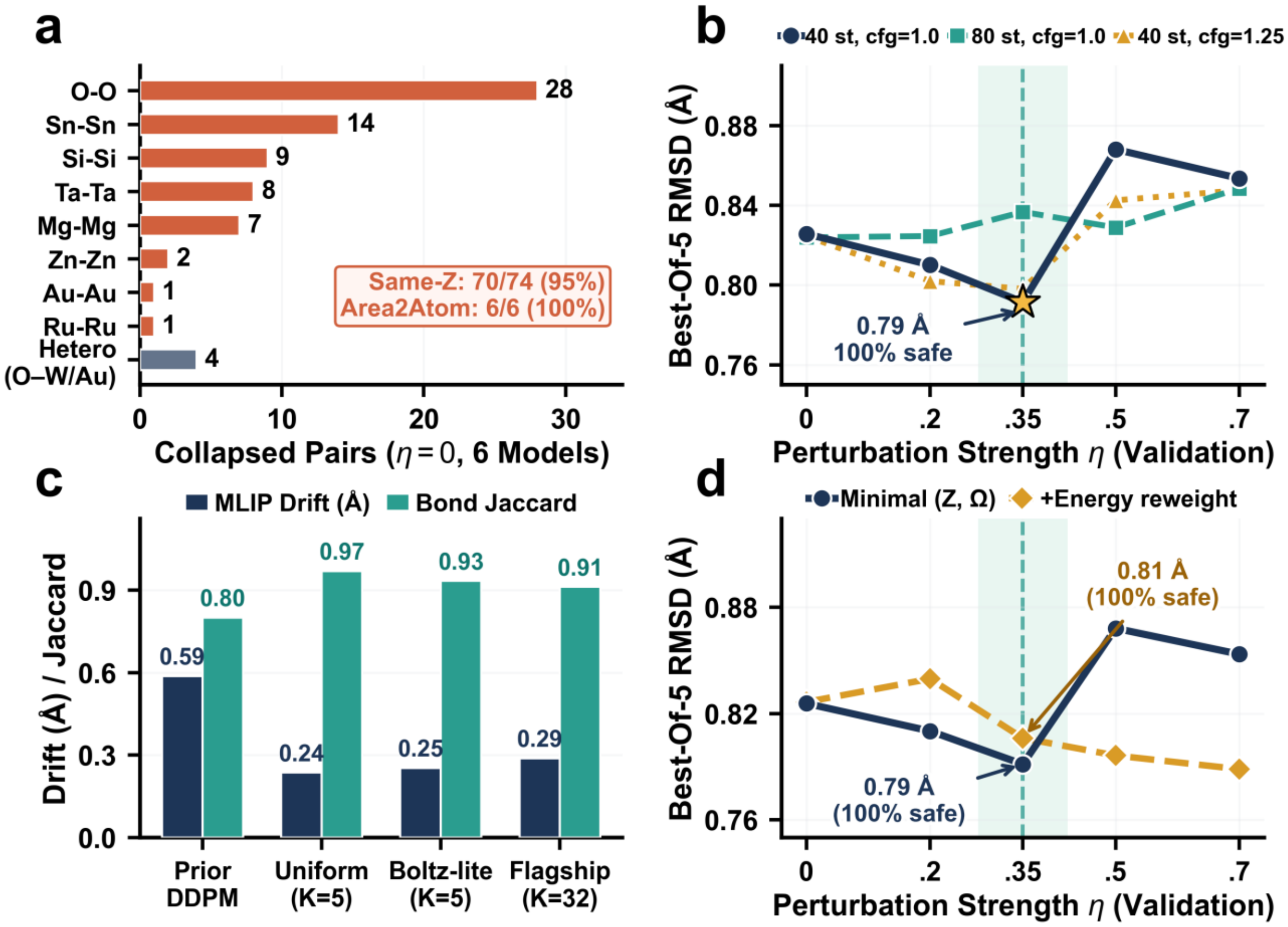

**Supplementary Fig. S4 | Identical-atom overlap census, validation perturbation tuning and training ablations.** a, Element-pair census of all 74 observed overlaps (<0.5 Å) across 3,060 unperturbed candidates from six cluster checkpoints (70/74 = 95% identical-element pairs). b, Validation sweep over $\eta \in \{0, 0.20, 0.35, 0.50, 0.70\}$ selecting $\eta = 0.35$ (0/510 observed overlaps, 0.79 Å median RMSD). c, Relaxation drift and bond-connectivity Jaccard versus an unaligned diffusion baseline ($K = 5$ on identical splits; matched-budget composition-only and shuffled-area controls appear in Supplementary Table S4). d, Uniform versus energy-reweighted training validation comparison.

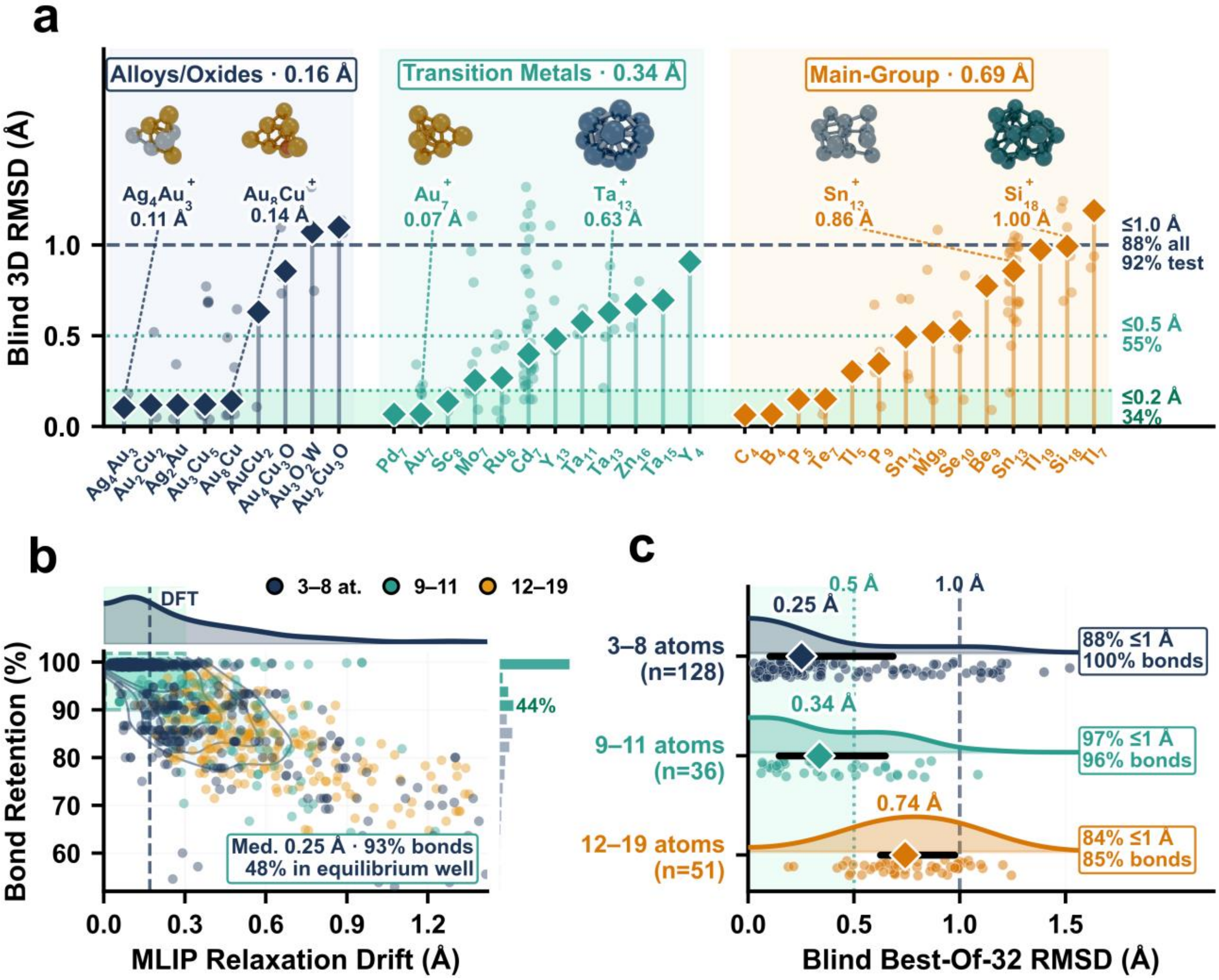

**Supplementary Fig. S5 | Structural performance across 35 non-training cluster formulas.** a, Median reference-selected best-of-32 RMSD for the combined 18 validation and 17 independent test formulas, sorted within chemical families (32/35 formula medians below 1.0 Å). b, Bond-set retention (Jaccard similarity) versus MACE-MPA-0 relaxation drift across the combined 215 validation and test structures. c, Distributions of reference-selected best-of-32 RMSD stratified by cluster size. Validation structures were used for model selection and are separated from the 113-structure independent test set in Supplementary Tables S2 and S3.

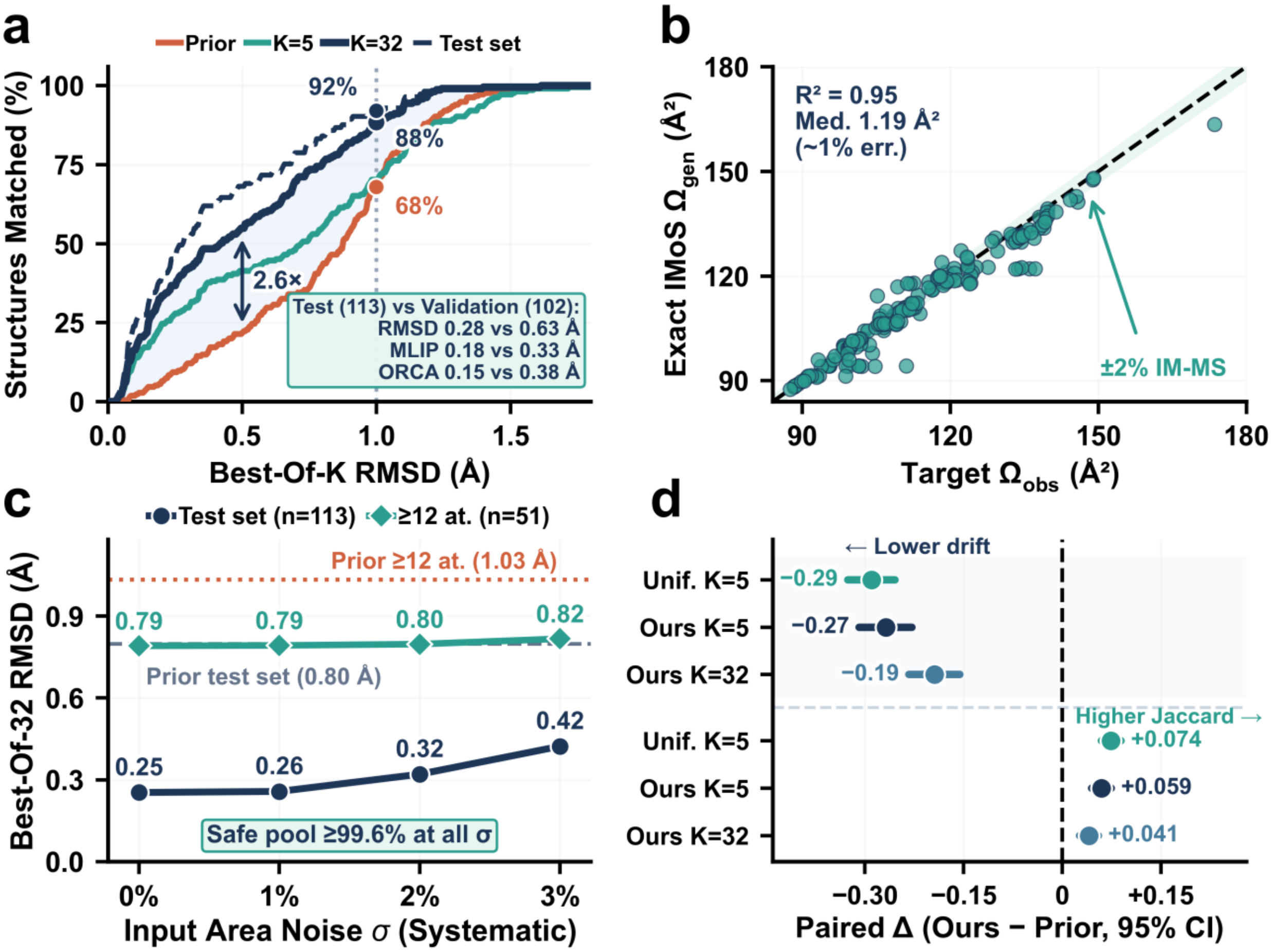

**Supplementary Fig. S6 | Error distributions, collision-area parity, input-noise robustness and paired bootstrap shifts.** a, Cumulative reference-selected RMSD distributions on the 113-cluster independent test set (92.0% ≤ 1.0 Å, median 0.28 Å) and combined 215-cluster validation-plus-test panel (88.4% ≤ 1.0 Å), compared with the $K = 5$ unaligned diffusion baseline. b, IMoS v1.12 collision-area parity across all 215 validation and test clusters ($R^2 = 0.95$, median absolute error 1.19 $Å^2$). c, Paired per-target Gaussian input-area noise perturbation (0–3%) on the 113-cluster independent test set (0%-noise rerun median 0.25 Å under paired noise seeds) and all 51 large clusters (≥12 atoms) from the combined 215-cluster panel. d, Paired bootstrap 95% confidence intervals (20,000 resamples across 215 clusters) relative to the $K = 5$ unaligned diffusion baseline.

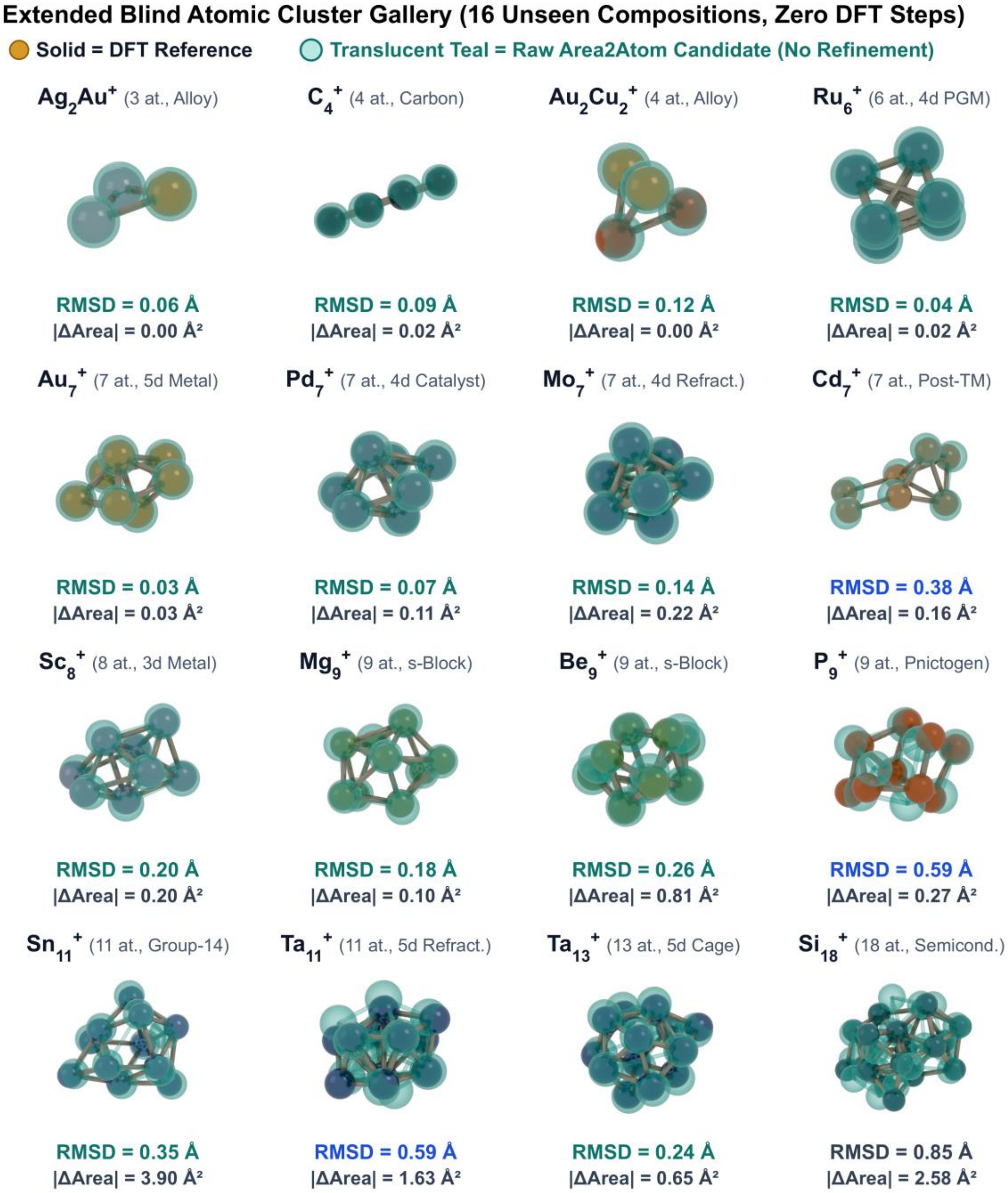

**Supplementary Fig. S7 | Atomic-cluster examples from non-training compositions.** Top-ranked (Top-1) raw, unrelaxed Area2Atom candidates (translucent teal) overlaid with DFT references (solid metallic spheres) after optimal rotation and matching of identical atoms. The 16 illustrative examples span 3–18 atoms across transition-metal, alloy and main-group non-training (validation and test) formulas; reference-selected and reference-free summary metrics are reported in Supplementary Table S3.

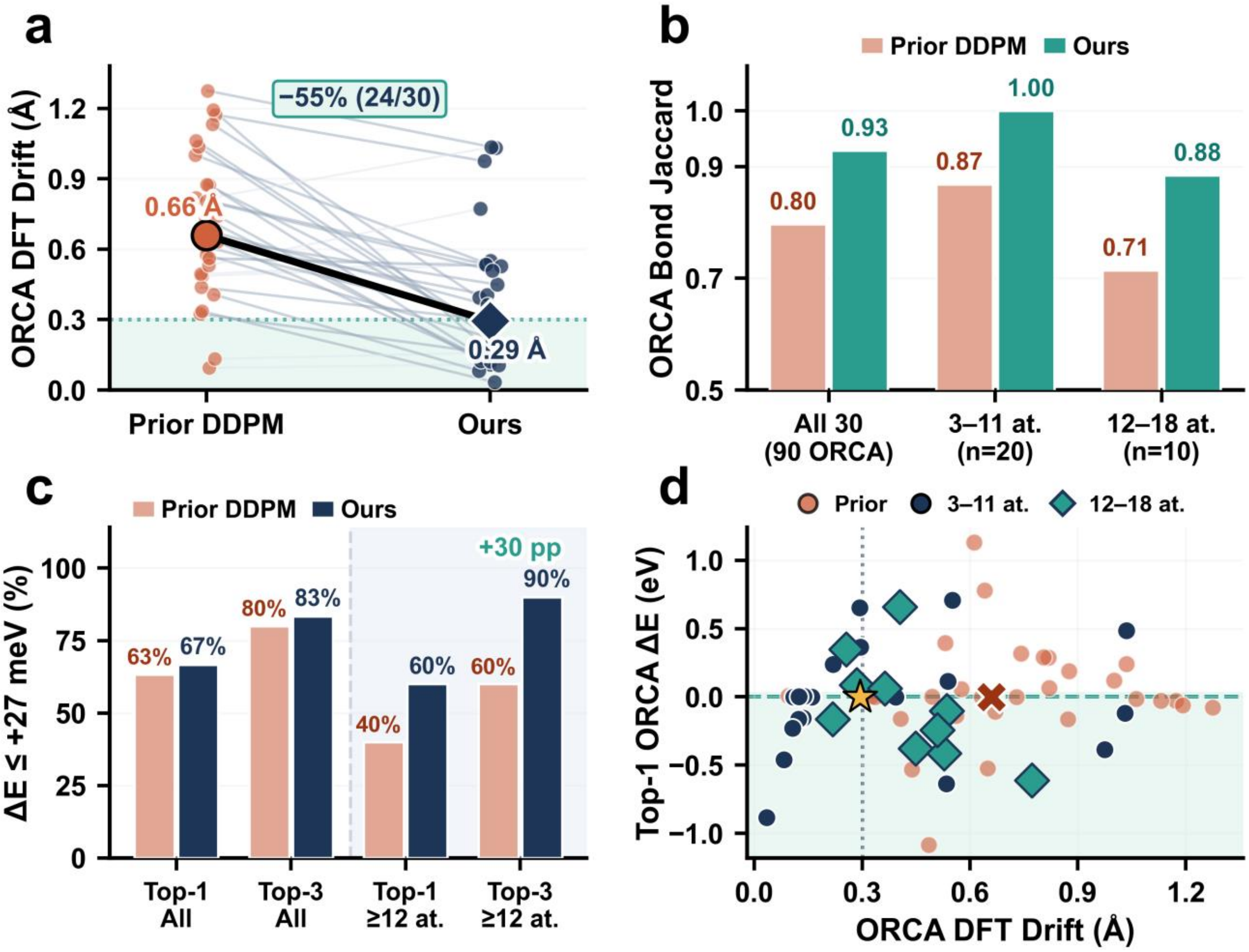

**Supplementary Fig. S8 | DFT assessment of 30 non-training cluster targets (3–18 atoms).** a, Coordinate displacement on ORCA DFT optimization for Area2Atom candidates and the $K = 5$ unaligned diffusion baseline across 30 assessed non-training clusters (22 validation, 8 independent test; full ledger in Supplementary Table S5). b, Bond-set Jaccard similarity after DFT optimization, pooled and stratified by cluster size (3–11 versus 12–18 atoms). c, Fractions within +27 meV of the reference energy for the highest-ranked candidate and the best of the top three candidates. d, Relative DFT energy, $\Delta E = E_{\mathrm{gen}} - E_{\mathrm{ref}}$ of the highest-ranked (Top-1) candidate (20/30 ≤ +27 meV and 22/30 ≤ +0.10 eV) versus Top-3 median optimization displacement (for example, 0.28 Å median versus 0.23 Å Rank-1 for $Sn_{13}^{+}$); across the top three candidates, 25/30 targets lie within +27 meV and 27/30 within +0.10 eV (Fig. 2b and Supplementary Table S5).

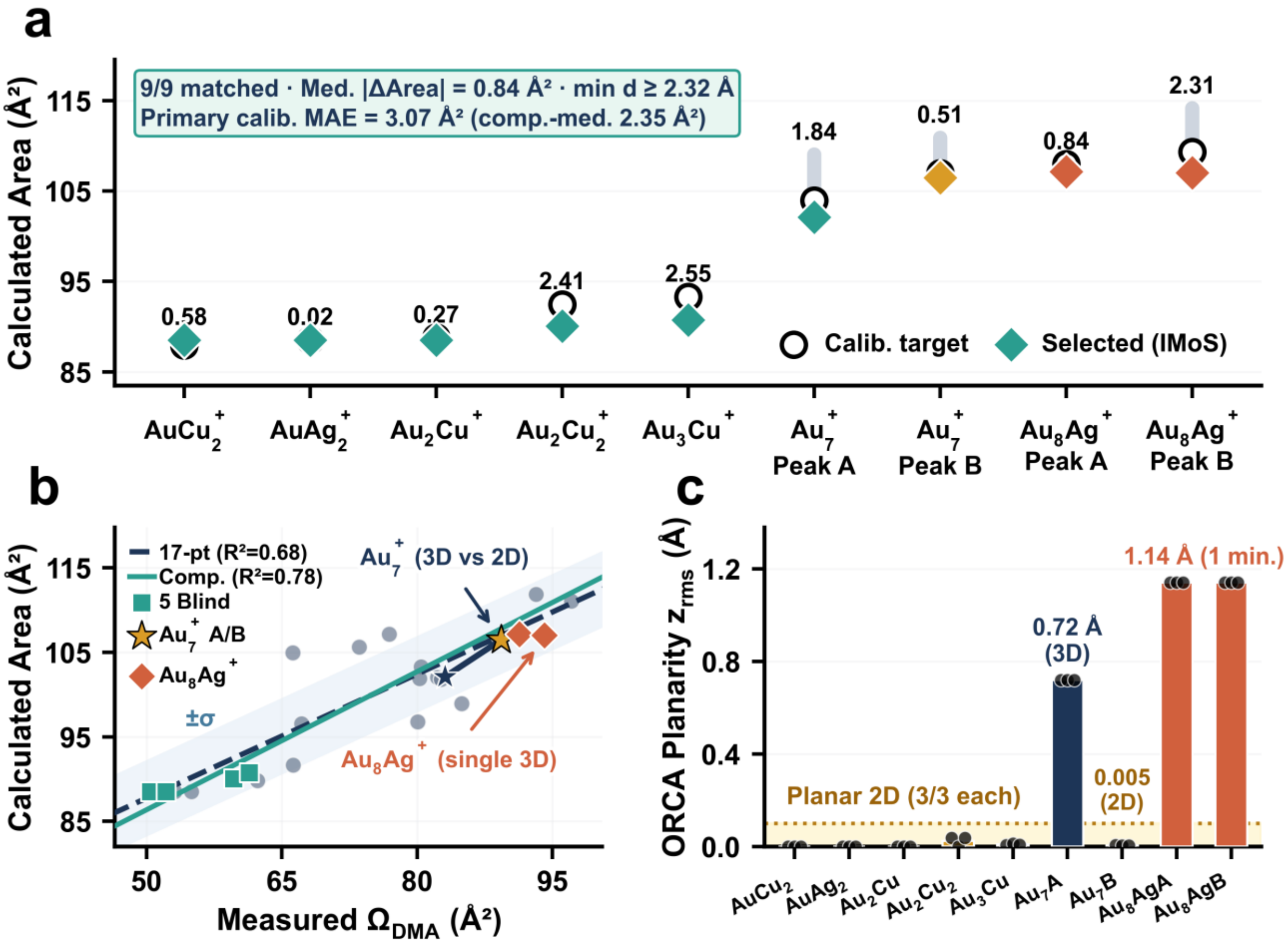

**Supplementary Fig. S9 | Complete nine-peak in-house nitrogen DMA-MS benchmark, calibration and DFT planarity.** a, Top-8 IMoS collision-area span (grey bars), calibrated target and selected candidate across all nine unseen experimental peaks from five-measurement DMA-MS means (median discrepancy 0.84 $Å^2$; minimum interatomic distance ≥ 2.32 Å). b, Primary 17-cation calibration ($R^2$ = 0.68, RMSE 4.35 $Å^2$, MAE 3.07 $Å^2$; LOCO CV RMSE 4.48 / MAE 3.41 $Å^2$) and composition-median fit ($R^2$ = 0.78, RMSE 3.81 $Å^2$, MAE 2.35 $Å^2$; LOCO CV RMSE 3.89 / MAE 2.59 $Å^2$) with overlaid non-training peaks (full peak widths and resampling details in Supplementary Table S7). c, ORCA out-of-plane thickness $z_{rms}$ across all 27 converged top-three candidates.

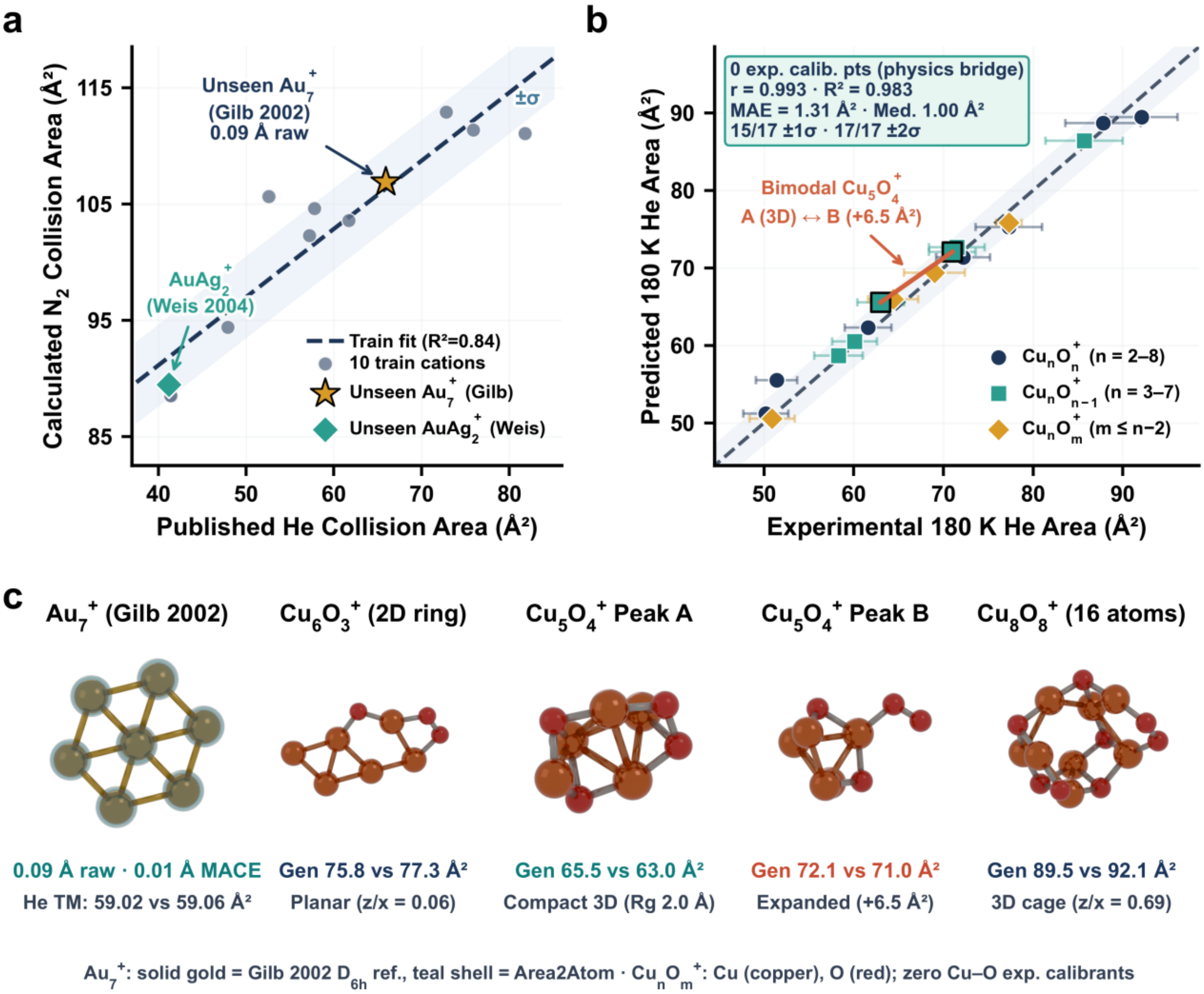

**Supplementary Fig. S10 | Independent published helium ion-mobility validation across Karlsruhe and Tohoku benchmarks.** a, Room-temperature He-to-$N_2$ calibration fitted on 10 training cations ($R^2 = 0.84$) recovering the published $Au_7^+$ ($D_{6h}$ wheel, 0.09 Å raw RMSD) and $AuAg_2^+$ targets. b, Direct 180 K He IMoS evaluation of reference-free top-ranked candidates across 17 published $Cu_nO_m^+$ peaks ($R^2 = 0.983$, MAE = 1.31 $Å^2$, zero experimental Cu–O calibrants; shaded bands show ±1σ and ±2σ error corridors). c, Representative predicted structures (including bimodal $Cu_5O_4^+$ with calculated 180 K He areas of 65.54 and 72.06 $Å^2$, separation 6.52 $Å^2$, shown as +6.5 $Å^2$); the Cu–O comparison assesses collision-area transfer, whereas $Au_7^+$ also permits retrospective structural comparison.

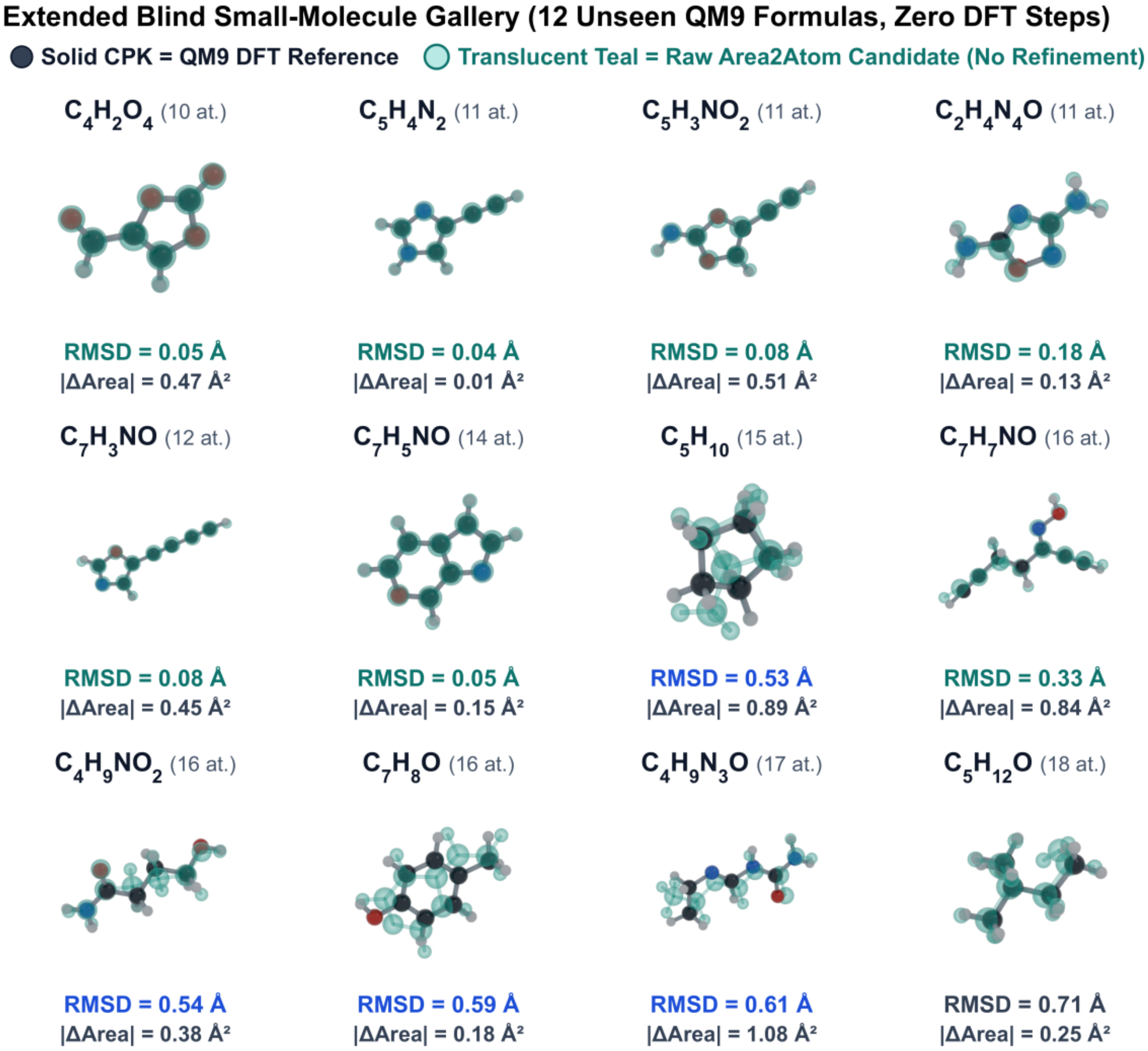

**Supplementary Fig. S11 | Small-molecule examples from non-training QM9 test formulas.** Top-ranked (Top-1) raw, unrelaxed Area2Atom candidates (translucent teal; zero DFT refinement steps) overlaid with QM9 DFT references (solid CPK spheres) after optimal rotation and matching of identical atoms across 12 independent test formulas (10–18 atoms), separate from the four examples in Fig. 4a. Collision areas use the uniform +1 charge convention (Methods); reference-selected and reference-free summary metrics appear in Supplementary Table S3.

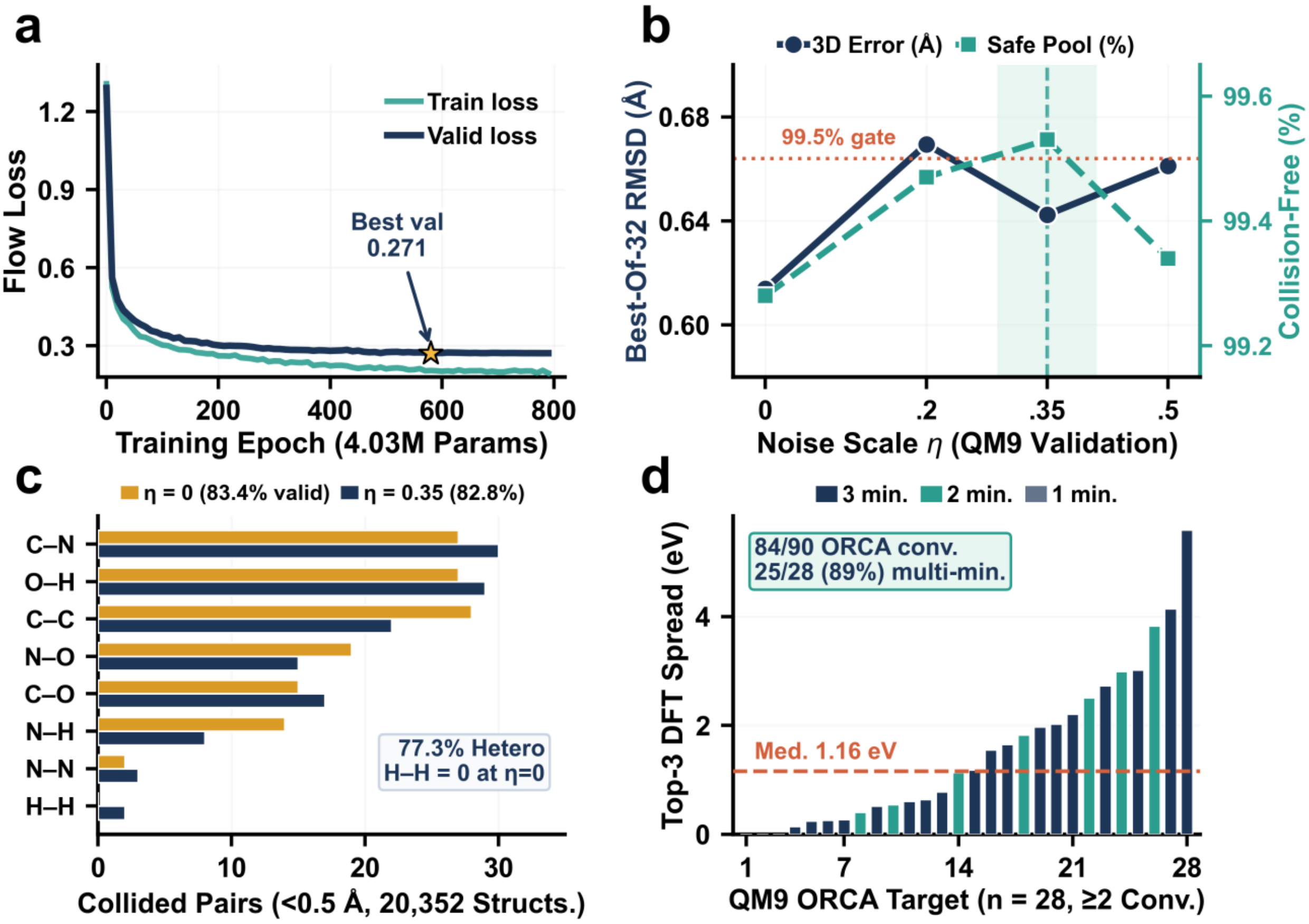

**Supplementary Fig. S12 | Small-molecule model training, validation, chemistry checks and DFT outcomes.** a, Training and validation flow-matching losses over 800 epochs (8.3 h on one RTX 3080 Ti GPU; logged curve minimum 0.271, exact epoch-580 checkpoint 0.270 in Supplementary Table S8). b, Perturbation-strength sweep on 100 small-molecule validation structures selecting $\eta = 0.35$ (99.53% of candidates without atomic overlaps). c, Element-pair overlap counts across 20,352 raw test candidates; 82.8% pass RDKit bond-perception and valence checks. d, ORCA DFT energy spread among optimized candidates for 28 test targets with at least two converged runs (84/90 calculations converge; 25/28 plotted targets yield multiple distinct optimized structures; Hessian frequency checks were not run for every outcome).

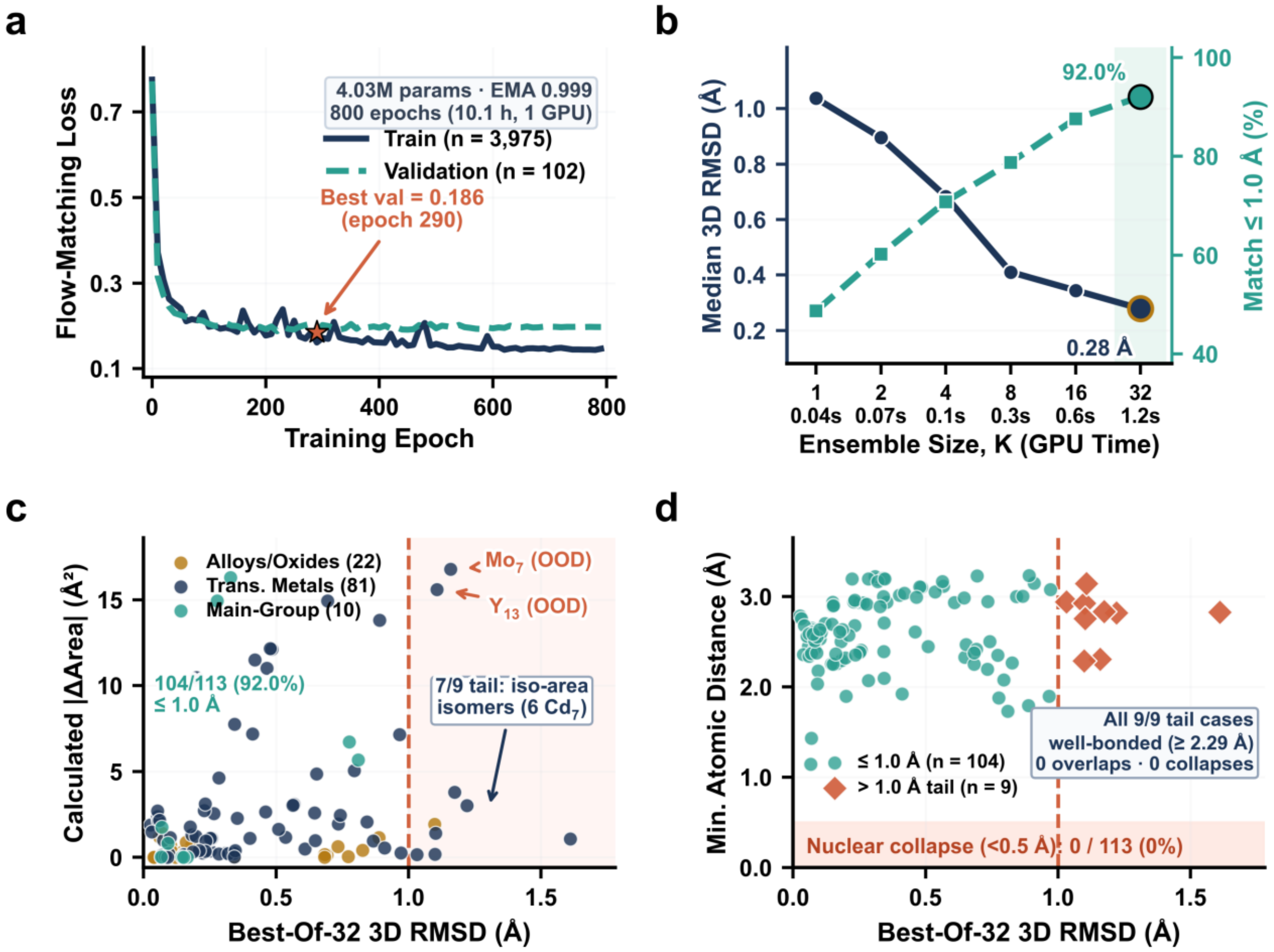

**Supplementary Fig. S13 | Cluster training, candidate-set size and independent test-set failure audit.** a, Cluster training and validation losses over 800 epochs (best validation loss 0.186 at epoch 290; 10.1 h on one RTX 3080 Ti GPU). b, Reference-selected best-of-$K$ performance for $K$ = 1–32 across 113 independent test structures: median RMSD improves from 1.04 to 0.28 Å, recovery within 1.0 Å rises from 48.7% to 92.0%, and generation takes 0.04 to 1.2 s. c, Collision-area discrepancy versus best-of-32 RMSD; 7 of the 9 cases above 1.0 Å are alternative isomers with matching areas. d, Minimum interatomic distance versus RMSD: no distance below 0.5 Å is observed among the 113 evaluated candidates, and all nine high-RMSD tail cases (>1.0 Å) have minimum distances of at least 2.29 Å.

**Supplementary Table S1 | Structured comparison of Area2Atom with closely related generative and inverse structure-elucidation approaches.**

| Method | Inputs | Outputs | Domains & Prior Info | Experimental Mobility Validation | Relationship to Area2Atom |
|---|---|---|---|---|---|
| **DarkChem (Colby et al., 2020; Ref. 21)** | Mass + collision area (latent space) | 1D SMILES strings | Small molecules; SMILES-trained decoder | In-silico/library area screening for SMILES candidates | Pioneering area-guided generative model for small-molecule SMILES; Area2Atom extends area conditioning directly to 3D coordinates across clusters and molecules |
| **GeoDiff (Xu et al., 2022; Ref. 27)** | 2D covalent bond graph | 3D molecular conformers | Small molecules (QM9/GEOM); requires bond map | Evaluated on 3D conformer benchmarks | Foundational 3D equivariant diffusion model for small-molecule conformers given a covalent bond graph; Area2Atom complements this by operating from formula and area without a predefined bond map |
| **EDM (Hoogeboom et al., 2022; Ref. 26)** | Atom count and optional scalar properties | Joint atom types + 3D coords | Small molecules (QM9/GEOM) | Evaluated on 3D molecular benchmarks | Foundational 3D equivariant diffusion model for small molecules; Area2Atom builds on equivariant 3D generation with collision-area conditioning and cluster scope |
| **Equivariant Flow Matching (Klein et al., 2023; Ref. 30)** | Unconditional / Boltzmann density | 3D atomic coordinates | Lennard-Jones clusters and alanine dipeptide | Evaluated on equilibrium simulation benchmarks | Adopted symmetry-aligned flow-matching framework; Area2Atom adds dual-channel collision-area conditioning and early-step stochastic perturbations for overlapping identical atoms |
| **DiffMS (Bohde et al., 2025; Ref. 24)** | MS/MS fragmentation spectra + formula | 2D molecular graphs | Small molecules with covalent fragments | Evaluated on tandem MS/MS spectral libraries | Complementary modality generating 2D molecular graphs from fragmentation spectra; Area2Atom targets 3D atomic coordinates from a single collision area across molecules and clusters |
| **Guided Adaptive Diffusion (Adel et al., 2026; Ref. 39)** | Interatomic potential / geometric guidance | 3D atomistic structures | Lennard-Jones & neutral gold clusters via evolutionary search | Evaluated on potential-guided cluster structure search | Complementary evolutionary diffusion framework for potential-driven cluster discovery; Area2Atom generates collision-area-conditioned 3D proposals directly prior to potential screening |
| **Area2Atom (This work)** | Composition + collision area (no bond map) | 3D atomic coordinates (40 ms/draw) | 48-elem. clusters (3–19 at.) & QM9 small molecules (10–22 at.) | In-house $N_2$ DMA-MS (9 peaks) + published He-IMS (19 peaks) | Uses e3nn and symmetry alignment; injects dual-channel collision area into every layer with early-step perturbations to generate cluster & molecular 3D candidates directly (Tables S4 and S6) |

**Supplementary Table S2 | Dataset partitions and core evaluation summary of Area2Atom across clusters and small molecules.**

| Dataset / Benchmark | Formulas | Structures | Size & Elements | Headline Accuracy & Notes |
| --- | --- | --- | --- | --- |
| **Cluster benchmark (48 elements, 3–19 atoms; 4,190 curated; 4,191 initial before 1 spin-contaminated exclusion)** | | | | |
| **Training split** | 324 | 3,975 | 3–19 at.; 48 elem. | Zero formula overlap with validation/test (neutral + cation) |
| **Validation split** | 18 | 102 | 3–19 at.; 15 elem. | Used for model and $\eta = 0.35$ selection (0/510 overlaps, 0.79 Å) |
| **Independent test split** | 17 | 113 | 3–15 at.; 14 elem. | Best-of-32: 92.0% ≤ 1.0 Å (med. 0.28 Å); ref.-free Top-3: 54.0% raw / 49.6% rel. (66.1% / 62.1% macro) |
| **ORCA DFT energy panel** | 13 (8 val, 5 test) | 30 (22 val, 8 test) | 3–18 at. (20 + 10) | PBE/def2-SVP → PBE0/def2-TZVP (90 runs): 27/30 ≤ +0.10 eV; 25/30 ≤ +27 meV; 23/30 ≤ ref. (Table S5) |
| **Small-molecule benchmark (QM9 C/H/N/O, 10–22 atoms; 4,095 curated; separately trained with identical architecture)** | | | | |
| **Training / Validation / Reserved** | 264 / 40 | 3,019 / 100 / 340 | 10–22 at.; C,H,N,O | SHA-256 formula split; 340 reserved structures never used for testing |
| **Independent test split** | 60 | 636 | 10–22 at.; C,H,N,O | Best-of-32: 90.6% ≤ 1.0 Å (med. 0.60 Å); 53.1% exact SMILES (52.5% all); IMoS $R^2 = 0.97$ |
| **Experimental mobility benchmarks (fixed cluster model weights, no retraining)** | | | | |
| **In-house $N_2$ DMA-MS (excluded from fitting)** | 7 (9 peaks) | 9 peaks | Au/Ag/Cu cations | Med. $\lvert\Delta\text{Area}\rvert = 0.84$ Å$^2$; $Au_7^+$ 3D/2D (100% in reported resampling); $Au_8Ag^+$ shared cage motif |
| **Published He-IMS (Karlsruhe / Tohoku)** | 18 (19 peaks) | 19 peaks | $Au_7^+$, $AuAg_2^+$, $Cu_nO_m^+$ | $Au_7^+$ $D_{6h}$ 0.09 Å raw RMSD; $Cu_nO_m^+$ 180 K He $R^2 = 0.983$, MAE 1.31 Å$^2$ |

All splits partition by canonical chemical formula. Full 723-formula split manifest is provided in Supplementary Data 1.

## Supplementary Table S3a | Candidate-selection separation, stricter geometric thresholds, bonding topology and formula-clustered 95% confidence intervals.

| Evaluation Mode | Ref. Used? | Median RMSD (Å) | ≤0.25 / 0.50 / 0.75 Å | ≤1.00 Å (95% CI) | Topology & Chemical Accuracy |
| --- | --- | --- | --- | --- | --- |
| **Test clusters (n = 113 structures across 17 unseen formulas; 95% CIs clustered by the 17 formulas)** | | | | | |
| **Best-of-32 raw (ref.-selected)** | Yes (oracle) | 0.28 (0.10–0.48) | 45.1 / 68.1 / 81.4% | 92.0% (86.2–98.7%) [macro 96.2%] | Jacc 0.98 · ΔCN 0.15 |
| **Best-of-32 relaxed (ref.-selected)** | Yes (oracle) | 0.35 (0.11–0.55) | 40.7 / 63.7 / 77.0% | 93.8% (88.8–100.0%) [macro 97.2%] | Jacc 0.95 · ΔCN 0.25 |
| **Top-3 physics (MACE + IMoS, raw coords)** | No (reference-free) | 0.94 (0.49–1.15) | 19.5 / 36.3 / 43.4% | 54.0% (40.6–70.7%) [macro 66.1%] | Jacc 0.77 · ΔCN 0.75 |
| **Top-3 physics (MACE + IMoS, relaxed coords)** | No (reference-free) | 1.03 (0.37–1.21) | 19.5 / 36.3 / 43.4% | 49.6% (38.9–63.9%) [macro 62.1%] | Jacc 0.75 · ΔCN 0.80 (56/113; matches S3b) |
| **Top-1 physics (MACE + IMoS, raw coords)** | No (reference-free) | 1.01 (0.73–1.18) | 15.9 / 33.6 / 38.1% | 48.7% (36.1–63.2%) [macro 59.0%] | Jacc 0.73 · ΔCN 0.75 |
| **Top-1 physics (MACE + IMoS, relaxed coords)** | No (reference-free) | 1.05 (0.61–1.22) | 16.8 / 34.5 / 40.7% | 46.9% (36.5–61.5%) [macro 61.0%] | Jacc 0.73 · ΔCN 0.86 (53/113; matches S3b) |
| **Top-1 raw surrogate (0 MACE/IMoS)** | No (reference-free) | 0.88 | — / 32.7% / — | 54.0% | Raw area-matching ranker |
| **QM9 test molecules (n = 636 molecules across 60 unseen formulas; 95% CIs clustered by the 60 formulas)** | | | | | |
| **Best-of-32 raw (ref.-selected)** | Yes (oracle) | 0.60 (0.51–0.67) | 29.9 / 41.2 / 66.4% | 90.6% (85.0–95.2%) | Jacc 0.81 · SMILES 53.1% (334/629; 52.5% all 636) |
| **Top-3 RDKit (valence + MMFF94)** | No (reference-free) | 1.00 (0.94–1.05) | 10.4 / 14.8 / 25.8% | 50.5% (44.1–57.1%) | Jacc 0.58 · SMILES 20.2% (127/629; 20.0% all 636) · 100% valid |
| **Top-1 RDKit (valence + MMFF94)** | No (reference-free) | 1.18 (1.12–1.23) | 5.5 / 7.2 / 14.0% | 31.6% (25.5–38.3%) | Jacc 0.50 · SMILES 9.9% (62/629; 9.7% all 636) · 100% valid |

Reference-selected best-of-32 coverage uses the reference geometry to choose the closest of 32 generated candidates. Reference-free ranking ('Top-3', 'Top-1') uses no reference geometry during selection; Top-3 success means at least one of the three highest-ranked candidates lies within the threshold. Both raw (pre-relaxation) and MACE-MPA-0-relaxed coordinates of physics-ranked cluster candidates are listed so Table S3a reconciles exactly with Table S3b (56/113 = 49.6% pooled, 62.1% formula-macro for relaxed Top-3; 53/113 = 46.9% pooled, 61.0% macro for relaxed Top-1). Pooled scores weight every structure equally, whereas formula-macro scores average within-formula recovery rates equally; 95% CIs resample the 17 cluster or 60 small-molecule test formulas (10,000 draws). High-energy isomers with similar areas and lower-energy alternatives (such as $Au_3Cu_5$) may contribute to differences between coverage and ranking. On QM9, exact non-isomeric canonical SMILES recovery (isomericSmiles=False, any of 32 raw draws) is reported on both the 629 RDKit-perceivable targets (334/629 = 53.1%; 7 strained references fail rdDetermineBonds(charge=0)) and all 636 targets (52.5%; 45.8% on the RMSD-closest draw alone), with mean heavy-atom coordination error 0.12 bonds per atom and at least one valence-valid candidate for all 636 test molecules.

## Supplementary Table S3b | Per-formula performance breakdown across all 17 independent cluster test formulas (n = 113 structures; 14 distinct elements).

| Formula | *n* | Atoms | Chemical Family | Best-of-32 raw (≤1 Å) | Bond Jaccard | Ref.-Free Top-3 rel. (≤1 Å) | Ref.-Free Top-1 rel. (≤1 Å) |
| --- | --- | --- | --- | --- | --- | --- | --- |
| **Cd7** | 33 | 7 | Transition metal | 0.40 Å (27/33, 82%) | 0.80 | 1.22 Å (12/33, 36%) | 1.23 Å (11/33, 33%) |
| **Au7** | 21 | 7 | Transition metal | 0.07 Å (21/21, 100%) | 1.00 | 0.22 Å (13/21, 62%) | 0.38 Å (12/21, 57%) |
| **Mo7** | 14 | 7 | Transition metal | 0.26 Å (13/14, 93%) | 0.97 | 0.72 Å (7/14, 50%) | 0.72 Å (7/14, 50%) |
| **Au3Cu5** | 10 | 8 | Alloy / oxide | 0.12 Å (10/10, 100%) | 0.95 | 0.95 Å (5/10, 50%) | 1.04 Å (4/10, 40%) |
| **Y13** | 7 | 13 | Transition metal | 0.48 Å (6/7, 86%) | 0.95 | 0.61 Å (4/7, 57%) | 0.61 Å (4/7, 57%) |
| **Ag4Au3** | 5 | 7 | Alloy / oxide | 0.11 Å (5/5, 100%) | 1.00 | 1.49 Å (0/5, 0%) | 1.49 Å (0/5, 0%) |
| **Au4Cu3O1** | 4 | 8 | Alloy / oxide | 0.86 Å (3/4, 75%) | 0.77 | 1.42 Å (0/4, 0%) | 1.70 Å (0/4, 0%) |
| **Ag2Au1** | 3 | 3 | Alloy / oxide | 0.12 Å (3/3, 100%) | 1.00 | 0.15 Å (3/3, 100%) | 0.15 Å (3/3, 100%) |
| **Be9** | 3 | 9 | Main group | 0.78 Å (3/3, 100%) | 0.81 | 0.95 Å (3/3, 100%) | 0.95 Å (3/3, 100%) |
| **P5** | 3 | 5 | Main group | 0.15 Å (3/3, 100%) | 1.00 | 0.02 Å (3/3, 100%) | 0.02 Å (3/3, 100%) |
| **Ta11** | 2 | 11 | Transition metal | 0.58 Å (2/2, 100%) | 0.78 | 0.75 Å (2/2, 100%) | 0.75 Å (2/2, 100%) |
| **Ta15** | 2 | 15 | Transition metal | 0.70 Å (2/2, 100%) | 0.70 | 1.18 Å (0/2, 0%) | 1.18 Å (0/2, 0%) |
| **Tl5** | 2 | 5 | Main group | 0.30 Å (2/2, 100%) | 0.67 | 1.77 Å (0/2, 0%) | 1.78 Å (0/2, 0%) |
| **B4** | 1 | 4 | Main group | 0.07 Å (1/1, 100%) | 1.00 | 0.03 Å (1/1, 100%) | 0.89 Å (1/1, 100%) |
| **C4** | 1 | 4 | Main group | 0.07 Å (1/1, 100%) | 1.00 | 0.04 Å (1/1, 100%) | 0.04 Å (1/1, 100%) |
| **Pd7** | 1 | 7 | Transition metal | 0.07 Å (1/1, 100%) | 1.00 | 0.07 Å (1/1, 100%) | 0.07 Å (1/1, 100%) |
| **Y4** | 1 | 4 | Transition metal | 0.91 Å (1/1, 100%) | 1.00 | 0.05 Å (1/1, 100%) | 0.05 Å (1/1, 100%) |
| **Total / Macro** | 113 | 3–15 | 14 test elements | 0.28 Å (104/113, 92.0%; macro 96.2%) | 0.98 | 1.03 Å (56/113, 49.6%; macro 62.1%) | 1.05 Å (53/113, 46.9%; macro 61.0%) |

Integer hit counts sum exactly to Table S3a: Best-of-32 raw 104/113 (92.0%, macro 96.2%), physics-ranked relaxed Top-3 56/113 (49.6%, macro 62.1%), and relaxed Top-1 53/113 (46.9%, macro 61.0%).

## Supplementary Table S4 | Controlled collision-area conditioning ablation against dedicated composition-only, shuffled-area and fourfold-budget controls.

| Model & Control Arm | Budget ($K$) | Best-of-$K$ Med. (Å) | ≤0.50 / ≤1.00 Å | Ref.-Free Top-1 / Top-3 (≤1 Å) | Paired Counts & Statistical Significance |
|---|---|---|---|---|---|
| **Test clusters (n = 113 across 17 unseen formulas; paired formula-clustered 10,000-draw bootstrap, seed 20261218)** | | | | | |
| **Area2Atom (true area; raw surr. rank)** | 32 | 0.267 | 67.3% / 93.8% | 50.4% / 59.3% (surr. only, no E) | Reference arm (76/113 ≤0.5 Å; 106/113 ≤1.0 Å) |
| **Shuffled-area control (wrong isomer)** | 32 | 0.984 | 18.6% / 52.2% | 30.1% / 36.3% (surr. only, no E) | ΔMean = −0.471 Å, $P < 10^{-4}$ (confirms area read) |
| **Dedicated composition-only (raw surr. rank)** | 32 | 0.301 | 58.4% / 91.2% | 54.0% / 68.1% (surr. only, no E) | ΔMean = −0.066 Å, $P = 0.0072$ (≤0.5 Å: +14 gained, −4 lost) |
| **MACE-MPA-0 relaxed + joint score (n = 113)** | 32 | 0.349 vs. 0.372 | 63.7% vs. 54.9% (≤0.5) | Joint Top-3: 54.9% vs. 49.6% (med. 0.87 vs. 1.01 Å) | Joint Top-3: +12 gained, −6 lost; MACE E-top1: 46.9% vs. 31.0% (+20/−2) |
| **MACE-MPA-0 relaxed + joint score (all 215)** | 32 | 0.476 vs. 0.560 | 52.6% vs. 44.7% (≤0.5) | Joint Top-1: 48.8% vs. 46.0%; Top-3: 58.1% vs. 55.8% | MACE E-top1: 49.8% vs. 38.1%; Joint Top-3 med. 0.861 vs. 0.920 Å |
| **Dedicated composition-only (4× budget)** | 128 | 0.195 | 70.8% / 92.9% | 48.7% / 64.6% (surr. only, no E) | 4× compute beats K=32 on oracle Best-of-K, not blind Top-1 |
| **QM9 test molecules (n = 636 across 60 unseen formulas; stereochemistry-sensitive SMILES & surrogate rank)** | | | | | |
| **Area2Atom (true collision area)** | 32 | 0.611 (rel. 0.342*) | 40.1% / 89.5% | 23.1% / 43.2% (surr. only) | 917/20,352 (4.51%; 4.56% perc.) · 294/636 any (46.2%; 46.7% perc.) · 82.9% valid |
| **Shuffled-area control (wrong isomer)** | 32 | 0.897 | 13.2% / 64.3% | 13.5% / 22.2% (surr. only) | 195/20,352 (0.96%; 0.97% perc.) · 16.7% any-SMILES · $P < 10^{-4}$ |
| **Dedicated composition-only (100% drop)** | 32 | 0.735 (rel. 0.692*) | 25.9% / 83.8% | 13.2% / 28.3% (surr. only) | 350/20,352 (1.72%; 1.74% perc.) · 2.62× ratio (95% CI 2.23–3.06×, $P < 10^{-4}$); any +154/−43 |
| **Dedicated composition-only (4× budget)** | 128 | 0.527 | 48.3% / 94.0% | 12.1% / 22.3% (surr. only) | 349/636 any-SMILES (54.9%; 55.5% perc.), but per-cand stays 1.73% (1,408/81,408; 1.75% perc.) & blind Top-3 half ($P < 10^{-4}$) |

Reconciliation with Supplementary Table S3a: both tables evaluate identical 800-epoch EMA weights, but differ in sampling seeds, ranking rules and QM9 SMILES stereochemistry flags. Table S3a evaluates frozen primary draws using MACE-MPA-0 + exact IMoS joint ranking on clusters (54.0% raw / 49.6% relaxed Top-3) and RDKit valence + MMFF94 ranking with non-isomeric SMILES (isomericSmiles=False; 334/629 = 53.1% any-in-32, 50.5% Top-3) on QM9. Table S4 uses paired ablation seed keys (rank1_paired for area-conditioned, unconditional and shuffled arms; comp_only for dedicated 800-epoch composition-only controls sampled strictly with cfg = 0.0) and reports both (i) zero-optimization surrogate-only ranking ($|\Omega_{surr} - \Omega_{obs}|$ without energy, where Area2Atom's narrow area spread makes energy-free surrogate sorting noisy: 59.3% vs. 68.1% on clusters) and (ii) MACE-MPA-0 relaxed energy-plus-area joint ranking (where Area2Atom leads composition-only on the 113 independent test clusters: 54.9% vs. 49.6% joint Top-3, +12 gained / −6 lost; 46.9% vs. 31.0% MACE energy Top-1, +20 / −2). On QM9, Table S4 used default stereochemistry-sensitive canonical SMILES (isomericSmiles=True), yielding 917/20,352 (4.51% of all draws; 4.56% of 20,128 perceivable-target draws) versus 350/20,352 (1.72% / 1.74%), a 2.62-fold enrichment (60-formula bootstrap 95% CI 2.23–3.06×; any-in-32: 294/636 vs. 183/636, +154 gained / −43 lost, +17.5% [95% CI +13.2% to +21.7%]). *Relaxed QM9 panel (117 compact/extended extreme isomers): Area2Atom halves median Best-of-32 RMSD (0.342 vs. 0.692 Å). All paired bootstrap tests used 10,000 formula-clustered resamples (seed 20261218), two-sided $P = 2 \times \min[P(\Delta \le 0), P(\Delta \ge 0)]$ with ties included conservatively in both tails, reporting zero sign-flips as $P < 10^{-4}$.

**Supplementary Table S5 | Complete 30-target ORCA DFT verification ledger (22 validation, 8 independent test targets across 13 non-training formulas; 90/90 optimizations force-converged).**

| Rank | Target | Split | Formula | At. | $q$ / $2S+1$ | Area ($Å^2$) | Top-3 $\Delta E$ (meV) | Lowest $\Delta E$ | Drift (Å) | Jaccard |
|---|---|---|---|---|---|---|---|---|---|---|
| **1** | t041 | Test | $Au_7$ | 7 | +1 / 1 | 98.2 | −883, −0.9, −0.1 | −883.1 | 0.03 | 1.00 |
| **2** | k000 | Val. | $P_9$ | 9 | +1 / 1 | 99.8 | −636, −635, −637 | −637.0 | 0.53 | 0.87 |
| **3** | k038 | Val. | $Sn_{13}$ | 13 | +1 / 2 | 138.9 | −612, −434, −425 | −612.0 | 0.77 | 0.79 |
| **4** | k047 | Val. | $Sn_{13}$ | 13 | +1 / 2 | 137.0 | −378, −455, −564 | −564.3 | 0.45 | 0.88 |
| **5** | k083 | Val. | $Au_2Cu_3O$ | 6 | +1 / 3 | 93.2 | −387, −478, −473 | −477.9 | 0.97 | 0.80 |
| **6** | t087 | Test | $Au_3Cu_5$ | 8 | +1 / 2 | 99.2 | −462, −461, −462 | −461.9 | 0.08 | 1.00 |
| **7** | k049 | Val. | $Sn_{13}$ | 13 | +1 / 2 | 132.3 | −414, −416, −212 | −416.0 | 0.53 | 0.94 |
| **8** | k026 | Val. | $Si_{18}$ | 18 | +1 / 2 | 139.7 | +659, +216, −360 | −360.2 | 0.40 | 0.89 |
| **9** | k058 | Val. | $Sn_{13}$ | 13 | +1 / 2 | 136.3 | −242, −353, +349 | −353.2 | 0.51 | 0.82 |
| **10** | k048 | Val. | $Sn_{13}$ | 13 | +1 / 2 | 134.6 | +61, +36, −349 | −349.2 | 0.36 | 0.87 |
| **11** | k097 | Val. | $Au_8Cu$ | 9 | +1 / 1 | 112.3 | −230, −229, −229 | −230.2 | 0.11 | 1.00 |
| **12** | k037 | Val. | $Sn_{13}$ | 13 | +1 / 2 | 135.1 | −164, −132, −135 | −164.5 | 0.22 | 0.97 |
| **13** | k094 | Val. | $Au_8Cu$ | 9 | +1 / 1 | 105.8 | −164, −164, −164 | −164.1 | 0.12 | 1.00 |
| **14** | k003 | Val. | $P_9$ | 9 | +1 / 1 | 101.2 | +653, −160, −160 | −160.4 | 0.29 | 0.93 |
| **15** | t099 | Test | $Au_7$ | 7 | +1 / 1 | 108.6 | −156, −152, −154 | −155.8 | 0.14 | 1.00 |
| **16** | k042 | Val. | $Sn_{13}$ | 13 | +1 / 2 | 134.0 | +349, −131, −130 | −131.2 | 0.26 | 0.91 |
| **17** | k090 | Val. | $Au_8Cu$ | 9 | +1 / 5 | 105.4 | −121, −120, −123 | −123.0 | 1.03 | 0.86 |
| **18** | k043 | Val. | $Sn_{13}$ | 13 | +1 / 2 | 138.0 | −104, +552, +122 | −104.4 | 0.53 | 0.85 |
| **19** | t095 | Test | $Au_7$ | 7 | +1 / 5 | 109.1 | +4.3, +0.9, −58 | −57.6 | 0.14 | 1.00 |
| **20** | t061 | Test | $P_5$ | 5 | +1 / 1 | 88.3 | −1.8, −1.5, −2.2 | −2.2 | 0.16 | 1.00 |
| **21** | t008 | Test | $Cd_7$ | 7 | +1 / 2 | 118.8 | −1.5, −0.1, −1.8 | −1.8 | 0.39 | 0.91 |
| **22** | k079 | Val. | $AuCu_2$ | 3 | +1 / 1 | 88.5 | −1.3, −0.5, −0.4 | −1.3 | 0.11 | 1.00 |
| **23** | t010 | Test | $P_5$ | 5 | +1 / 1 | 88.3 | −0.7, −0.7, −1.2 | −1.2 | 0.16 | 1.00 |
| **24** | k091 | Val. | $Au_8Cu$ | 9 | +1 / 1 | 105.8 | +0.7, +1.9, +0.8 | +0.7 | 0.12 | 1.00 |
| **25** | k093 | Val. | $Au_8Cu$ | 9 | +1 / 5 | 106.6 | +486, +6.6, +5.0 | +5.0 | 1.03 | 0.86 |
| **26** | k044 | Val. | $Sn_{13}$ | 13 | +1 / 2 | 133.9 | +87, +92, +39 | +38.7 | 0.28 | 0.91 |
| **27** | k020 | Val. | $Se_{10}$ | 10 | +1 / 2 | 118.2 | +365, +100, +98 | +98.4 | 0.30 | 1.00 |
| **28** | t070 | Test | $Tl_5$ | 5 | +1 / 3 | 112.4 | +115, +127, +130 | +115.1 | 0.54 | 1.00 |
| **29** | k014 | Val. | $P_9$ | 9 | +1 / 1 | 100.1 | +707, +131, +372 | +130.6 | 0.55 | 0.93 |
| **30** | k033 | Val. | $Sn_{11}$ | 11 | +1 / 2 | 120.8 | +239, +241, +238 | +237.8 | 0.22 | 0.67 |

All 30 targets are distinct isomers with zero training-formula overlap, selected by deterministic round-robin stratification over three size classes (≤8, 9–11, ≥12 atoms) × chemical class × spin class (seed 20260531). Every target’s top-three candidates and reference structure were computed with identical charge ($q$), spin multiplicity ($2S+1$) and ORCA 6.1.1 protocol (PBE/def2-SVP optimization followed by PBE0/def2-TZVP single-point energy, def2-ECP for heavy elements, UKS for open-shell doublets/triplets/quintets). Top-3 $\Delta E$ lists relative energies in reference-free ranking order (Rank 1, Rank 2, Rank 3; values with $|\Delta E| < 10$ meV are given to one decimal place), Lowest $\Delta E$ is the minimum across the three ranked candidates (plotted in Fig. 2b), and Drift and Jaccard report medians across the three ranked candidates. Main-text Fig. 2a displays each target’s Rank-1 candidate alone: $P_5^+$ (t010: $\Delta E = -0.7$ meV, drift 0.16 Å), $Au_3Cu_5^+$ (t087: −462 meV, 0.08 Å), $Au_8Cu^+$ (k091: +0.7 meV, 0.12 Å) and $Sn_{13}^+$ (k044: +87 meV, 0.23 Å). Split consistency: independent test (8 targets) 7/8 ≤ +27 meV and ≤ +0.10 eV; validation (22 targets) 18/22 ≤ +27 meV and 20/22 ≤ +0.10 eV; combined 25/30 (83.3%) ≤ +27 meV, 27/30 (90.0%) ≤ +0.10 eV, 23/30 ≤ 0 meV (25/30 ≤ +10 meV).

**Supplementary Table S6 | Fair end-to-end workflow comparison against modern MACE-MPA-0 random-start blind search across the 30 DFT benchmark clusters (identical RTX 3080 Ti GPU, 4 workers).**

| Workflow (30 DFT Targets) | Candidates / Target | 4-Worker GPU Relax (30 tgt) / 1-Worker + IMoS (per tgt) | MACE Steps & Conv. | Ref.-Free Top-1 / Top-3 (≤1 Å) | Best-of-*N* Med. (≤0.5 Å) |
| --- | --- | --- | --- | --- | --- |
| **Area2Atom + MACE-MPA-0 + Area Screen** | 32 | 21.3 min (1,279 s; +35.7 s gen) / 3.4 min (206 s) | 39.9 steps · 97.1% | 50.0% / 60.0% (med. 1.02 / 0.90 Å) | 0.459 Å (50.0%) |
| **MACE-MPA-0 Blind Search (equal budget)** | 32 | 44.3 min (2,657 s; 2.1× relax) / 6.5 min (390 s) | 88.5 steps · 87.4% | 33.3% / 46.7% (med. 1.16 / 1.04 Å) | 0.686 Å (26.7%) |
| **MACE-MPA-0 Blind Search (6.25× budget, surr.)** | 200 | 4.67 h (16,813 s; 13.1× relax) / 37.5 min (2,250 s; 11.0×) | 88.5 steps · 87.4% | 46.7% / 50.0% (med. 1.05 / 1.02 Å) | 0.413 Å (53.3%) |
| **MACE-MPA-0 Blind Search (6.25×, exact IMoS)** | 200 | 4.67 h GPU + local CPU IMoS (240/240 ok) | Surr.–IMoS MAE 0.81 $Å^2$ | 46.7% / 53.3% (med. 1.09 / 0.90 Å) | Top-1 IMoS MAE 2.73 $Å^2$ |
| **Conventional pure-DFT isomer search** | ~200 | ~5.8 days / target (extrapolated, 32 CPU cores) | ORCA PBE/def2-SVP | Reference baseline (66× slower DFT leg) | — |

Exact stage definitions: four-worker GPU times measure total MACE-MPA-0 relaxation wall time across all 30 targets on one RTX 3080 Ti GPU (excluding local CPU IMoS; 16,813 / 1,279 s = 13.1×; generation adds 35.7 s for Area2Atom and 3.2 s for 6,000 random starts). Single-worker per-target times (Fig. 2c) add per-target MACE-MPA-0 relaxation (170.5 s for Area2Atom K = 32; 354.3 s for blind N = 32; 2,214.1 s for blind N = 200) plus exact local CPU IMoS v1.12 for the top eight candidates (35.5 s/target), giving 206 s (3.4 min) versus 2,250 s (37.5 min; ratio 11.0×). All MACE-MPA-0 relaxations used identical stopping criteria (L-BFGS, $f_{\text{max}} < 0.03$ eV $Å^{-1}$, maximum 250 steps). All 240 lowest-energy top-eight blind-search candidates (8 per target across all 30 targets) were verified on local CPU workers with exact IMoS v1.12 (298 K $N_2$, TMLJ 4–6–12, 240/240 converged, surrogate-versus-IMoS MAE 0.81 $Å^2$). Even at 13.1-fold greater GPU relaxation wall time, blind search trails Area2Atom on reference-free Top-3 accuracy.

## Supplementary Table S7 | Experimental calibration sensitivity, leave-one-composition-out cross-validation (LOCO CV) and 10,000-draw uncertainty propagation for in-house nitrogen DMA-MS assignments.

| Target / Calibration Model | Experimental Input ($Å^2$) | Calibrated Target Mean ± s.d. (95% CI, $Å^2$) | Fit / Peak Separation ($Å^2$) | Assignment Stability & Error Summary |
| --- | --- | --- | --- | --- |
| **Cross-instrument linear calibration fits strictly on 17 known training cations (5-measurement means; 0 test peaks used)** | | | | |
| **Primary 17-cation fit (lowest-E struct.)** | 53.1–97.1 $Å^2$ (17 ions) | a = 0.490 ± 0.071, b = 63.24 ± 5.82 $Å^2$ | $R^2$ = 0.68 · RMSE 4.35 · MAE 3.07 | LOCO CV: RMSE 4.48 · MAE 3.41 · med. 2.15 $Å^2$ (outlier $Au_3Cu_2^+$ +9.25 $Å^2$) |
| **Composition-median fit (train median/formula)** | 53.1–97.1 $Å^2$ (17 ions) | a = 0.546, b = 59.07 $Å^2$ | $R^2$ = 0.78 · RMSE 3.81 · MAE 2.35 | LOCO CV: RMSE 3.89 · MAE 2.59 · med. 1.03 $Å^2$ |
| **Fitted-line & peak-centre uncertainty propagation under Primary fit (10,000 resamples, seed 42)** | | | | |
| **$Au_7^+$ Peak A (in-house, n = 5)** | 83.08 ± 0.05 (FWHM 6.19) | 103.93 ± 1.02 (101.92–105.94) | — | 100.0% (10,000/10,000) compact 3D cage ($z_{rms}$ = 0.72 Å; pre-DFT 0.74 Å) |
| **$Au_7^+$ Peak B (in-house, n = 5)** | 89.31 ± 0.05 (FWHM 6.97) | 106.93 ± 1.20 (104.47–109.25) | $\Delta\Omega$ = 3.01 ± 0.45 | 100.0% (10,000/10,000) planar 2D wheel ($z_{rms}$ < 0.01 Å); 100% joint split |
| **$Au_8Ag^+$ Peak A & B (in-house, n = 5)** | 91.33 / 94.11 ± 0.11 (FWHM 3.35–3.63) | 107.91 ± 1.29 / 109.25 ± 1.42 | $\Delta\Omega$ = 1.34 ± 0.22 | 100.0% shared 3D cage ($\Delta E$ = 1 meV); unresolved minor cage isomers remain possible within peak widths |
| **Fitted-line & peak-centre uncertainty propagation under Composition-median fit (MAE = 2.35 $Å^2$)** | | | | |
| **$Au_7^+$ Peak A & B (in-house, n = 5)** | 83.08 / 89.31 ± 0.05 | 104.43 ± 1.13 / 107.83 ± 1.37 | $\Delta\Omega$ = 3.40 ± 0.32 | 100.0% (10,000/10,000) simultaneous Peak A = 3D & Peak B = 2D |
| **$Au_8Ag^+$ Peak A & B (in-house, n = 5)** | 91.33 / 94.11 ± 0.11 | 108.93 ± 1.46 / 110.45 ± 1.58 | $\Delta\Omega$ = 1.52 ± 0.17 | 100.0% shared 3D cage (unresolved minor cage isomers remain possible) |

Experimental nitrogen peak centres and FWHMs are five-measurement means ± s.d. from Ref. 49 (raw traces and deconvolution fits appear in Ref. 49). The reported peak-centre s.d. (for example, ±0.05 $Å^2$ for $Au_7^+$) quantifies run-to-run repeatability across five scans and excludes systematic uncertainty from two-component Gaussian deconvolution or baseline choice; single-peak broadening is reflected in the FWHM (6.19 and 6.97 $Å^2$ for $Au_7^+$, comparable to the 6.23 $Å^2$ uncalibrated peak spacing). Cross-composition prediction scatter for unseen formulas is quantified by leave-one-composition-out cross-validation (LOCO CV: RMSE 4.48 / MAE 3.41 $Å^2$ primary; RMSE 3.89 / MAE 2.59 $Å^2$ composition-median), which is comparable to or exceeds the calibrated $Au_7^+$ peak separation (3.01 ± 0.45 $Å^2$ primary; 3.40 ± 0.32 $Å^2$ composition-median, where the common intercept cancels) and differs from the fitted-line uncertainty (1.0–1.4 $Å^2$). The 10,000-draw resampling propagates fitted calibration-line covariance and run-to-run peak-centre repeatability by rescoring each peak’s fixed Top-8 candidate pool, without accounting for deconvolution model error or cross-composition bias. Independently, Fig. 5a regenerates fresh $K$ = 32 ensembles across 96–116 $Å^2$, showing 0% planar candidates across 96–104 $Å^2$, 9.4% at 106 $Å^2$, 65.6% at 108 $Å^2$ and 78.1–93.8% across 110–116 $Å^2$. These intervals therefore quantify ranking stability under the specified models rather than absolute assignment confidence; the $Au_7^+$ cage and wheel assignments remain tentative pending independent spectroscopy.

**Supplementary Table S8 | Model architecture, training hyperparameters, computational budget and T1–T7 verification tests.**

| Category / Component | Cluster Model | Small-Molecule Model (QM9) | Specification / Verification |
|---|---|---|---|
| **Architecture (identical across both separately trained domain models)** | | | |
| **Backbone & parameters** | 5 equivariant blocks (4,030,491) | 5 equivariant blocks (4,030,491) | e3nn irreps: 52×0e + 20×1o + 8×1e + 10×2e |
| **Graph & distance basis** | Full graph, $r_c$ = 15 Å | Full graph, $r_c$ = 15 Å | 48 RBFs (36 dense 1–6 Å + 12 ext. 6–15 Å), $l_{max}$ = 2 |
| **Conditioning channels** | $\Omega$ and $\Omega/N^{2/3}$ (affine/gate) | $\Omega$ and $\Omega/N^{2/3}$ (affine/gate) | 15% dropout to learned 64-d null token (never zero scalar) |
| **Training & sampling protocol** | | | |
| **Optimizer & schedule** | AdamW, lr $3×10^{-4}$, 800 ep | AdamW, lr $3×10^{-4}$, 800 ep | Batch 32, 20-ep warmup, cosine decay, EMA 0.999 |
| **Training wall time (1 GPU)** | 10.1 h (best val 0.186, ep 290) | 8.3 h (best val 0.270, ep 580) | Single NVIDIA RTX 3080 Ti (12 GB VRAM) |
| **40-step sampler** | $\eta = 0.35$ ($t \geq 0.08$), Heun | $\eta = 0.35$ ($t \geq 0.08$), Heun | 0.04 s/candidate (1.2 s for 32); power-law grid $p = 1.5$ |
| **Automated integrity & equivariance test suite (T1–T7)** | | | |
| **T1–T2: Budget & exact E(3)** | 4.030 M; $4.8×10^{-7}$ Å (fp32) | Identical architecture | $1.2×10^{-11}$ Å in fp64 under arbitrary rotation + reflection |
| **T3–T5: Buffers & null branch** | PASS (0 drift; exact null) | PASS (0 drift; exact null) | Normalization locked in checkpoint; cfg=0 uses null token |
| **T6–T7: Alignment & zero leak** | PASS (0.054 Å; 0 overlap) | PASS (0 overlap across 364) | Zero formula overlap verified across all 723 formulas |